\documentclass[fleqn,10pt]{SelfArx} 

\definecolor{color1}{RGB}{0,0,90} 
\definecolor{color2}{RGB}{0,20,20} 

\usepackage{booktabs}
\usepackage{tabularx}
\usepackage{array}
\usepackage{adjustbox}
\usepackage{amsmath}
\usepackage{makecell}
\usepackage{hyperref} 
\hypersetup{hidelinks,colorlinks,breaklinks=true,urlcolor=color2,citecolor=color1,linkcolor=color1,bookmarksopen=false,pdftitle={When Star Ratings Become Targets: Auditing Goodhart's Law in Contracted Service Networks via Multi-Tier and Semantic Review Decomposition},pdfauthor={Michael Fire}}

\JournalInfo{Preprint} 
\Archive{} 

\PaperTitle{When Star Ratings Become Targets: Auditing Goodhart’s Law in Contracted Service Networks via Multi-Tier and Semantic Review Decomposition} 

\Authors{Michael Fire} 
\affiliation{\textit{The Stein Faculty of Computer and Information Science, Ben Gurion University, Beer-Sheva, Israel}} 
\affiliation{*\textbf{Corresponding author}: mickyfi@bgu.ac.il} 

\newcommand{\keywordname}{Keywords} 

\Abstract{
High ratings may reassure consumers, but what do they tell us about services whose technical quality is hard to judge? In insurance-contracted auto repair, garages must meet the expectations of both the insurer paying for the work and the customer receiving it. These interests do not always align. Drawing on Goodhart's law and principal--agent theory, we examine how well public ratings and insurer-published scores reflect customers' experiences with the repairs themselves. Here, we collected the complete Google Maps review histories (over \(135{,}000\) reviews) of \(731\) garages and bodyshops in three major insurers' networks and a comparison group. Our framework pools ratings, weights providers equally, flags review-solicitation campaigns, and classifies review text without seeing star ratings. This lets us separate generic five-star reviews from reviews about repair quality, parts, delays, or the insurer's appraiser. We check this classification against two annotators working independently and a large language model. Moreover, we present a novel provider-level Goodhart Distortion Index (GDI) that measures the gap between overall ratings and ratings from substantive reviews.

We find three main patterns: First, one insurer awards perfect or near-perfect scores to \(80.3\%\) of its active contracted garages. However, these scores have only a weak relationship with repair-specific customer ratings (Spearman \(\rho = 0.28\)). At these top-scoring garages, more than \(20\%\) of substantive reviews give just one or two stars. Second, five-star reviews offering little specific detail make up \(71.1\%\) of all reviews. Overall ratings exceed substantive-review ratings by \(0.67\)--\(0.83\) stars across insurer networks. Third, burst detection identifies sudden waves of reviews, \(95\%\) of which are five-star. These apparent review campaigns occurred at \(42\)--\(46\%\) of contracted garages, compared with \(24\%\) of comparison garages. In 2026, contracted-network reviews averaged $4.59$ stars, yet $21.8\%$ of detailed reviews gave only one or two stars. High ratings can mask persistent dissatisfaction with the repairs themselves. Our framework measures that gap and provides platforms, insurers, and regulators with a way to look past the stars. Where customers cannot judge the work, ratings should be judged by what they reveal about it.}

\begin{document}

\flushbottom 

\maketitle 


\thispagestyle{empty} 


\section{Introduction} 
Consumers often turn to online ratings when choosing a service provider, using other customers' experiences to judge what they can expect \cite{dellarocas2003digitization}. This information is especially valuable in credence service markets, where customers may find it difficult to assess technical quality even after the work is done \cite{dulleck2006credence}. Automotive repair is a case in point: a vehicle may look satisfactory when collected, yet problems with structural repairs, replacement parts, or paintwork may only emerge later. Ratings can help consumers make decisions under this uncertainty, but much depends on what reviewers describe and whose experiences appear in the reviews \cite{archak2011pricing,schoenmueller2020polarity}.

In insurance-contracted repair networks, garages have two parties to satisfy: the insurer, which negotiates repair costs and sends them customers, and the policyholder, who relies on them to repair the vehicle properly. Their priorities may differ, leaving garages to balance competing expectations around cost, turnaround time, and technical quality~\cite{bernheim1986common,holmstrom1991multitask}. Public ratings and insurer-published scores help consumers compare garages, but they also motivate garages to focus on improving their scores~\cite{dellarocas2003digitization,luca2016fake}. The concern, reflected in Goodhart's law, is that higher scores may not always mean better service when the scores themselves become the goal \cite{strathern1997ratings}. A garage may find it easier and cheaper to encourage positive reviews than to fix recurring repair issues or hire additional staff. This raises our central research question: \emph{How well do public and insurer-published ratings reflect customers' experiences with repairs, and how does this relationship differ between insurer-contracted and comparison providers over time?}

Research on online reviews suggests that average ratings may not tell the whole story about customers' experiences. Customers choose whether to leave a review, ratings often cluster at the positive end of the scale, and asking for reviews can change both who responds and the ratings they give~\cite{schoenmueller2020polarity,karaman2021solicitations}. Such requests can also bring in customers who would otherwise remain silent, making the feedback more representative~\cite{karaman2021solicitations}. A brief positive review tells us little about technical quality, but brevity alone is not evidence of manipulation. Previous studies have developed methods to identify deceptive reviews and assess the amount of useful information they contain~\cite{archak2011pricing,ott2011deceptive,mudambi2010helpful}. Building on this work, we ask how our understanding of overall ratings changes when we distinguish general praise from detailed accounts of the service itself.

We examine this question in insurance repair networks, where the insurer pays for repairs and helps direct customers to a garage, while the customer receives the service. Much of the research on online reviews focuses on retail, hospitality, and digital marketplaces~\cite{dellarocas2003digitization,karaman2021solicitations,mudambi2010helpful}. Insurance repair networks allow us to explore what ratings reveal when the party paying for a service differs from the person using it. We also look closely at what customers describe in their reviews. Friendly staff, clear communication, and an efficient reception process all matter, but a garage may receive praise for these aspects while also attracting complaints about repair quality, replacement parts, or delays. Distinguishing between these experiences can reveal problems that are difficult to see in a single average rating \cite{archak2011pricing}.

\begin{figure*}[t!]
  
        \centering
        \includegraphics[width=\textwidth]{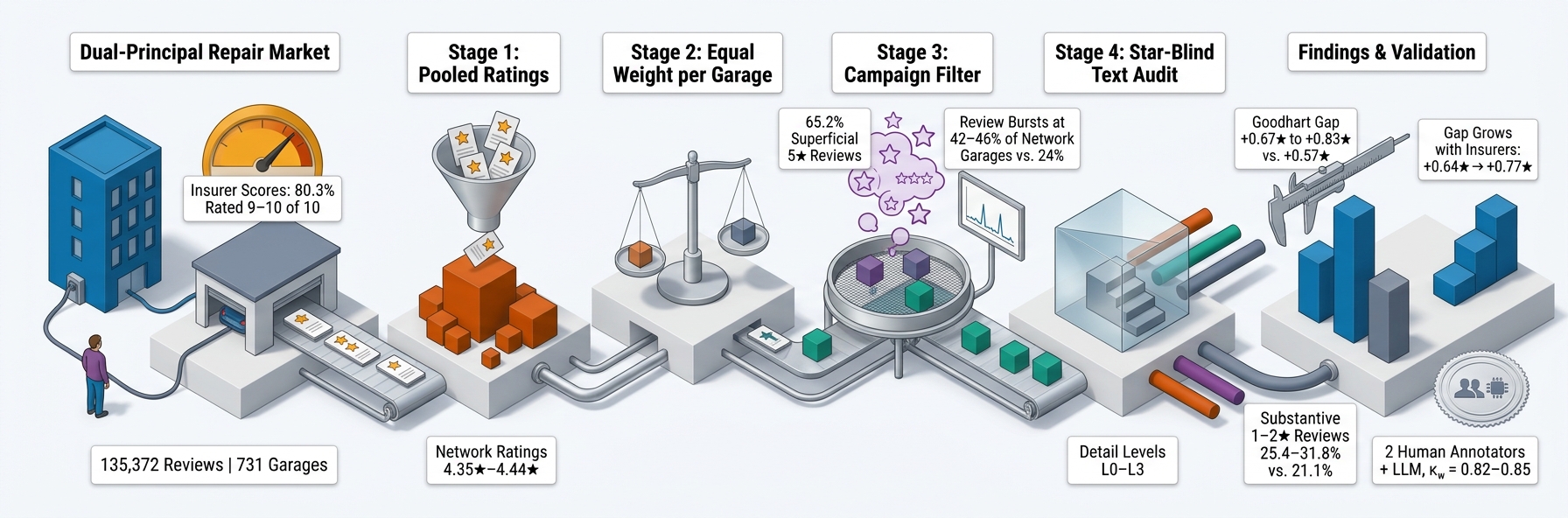}
       \caption{\textbf{Overview of the four-stage framework.}
        We examine how well ratings reflect customers' repair experiences using $135{,}372$ reviews of $731$ garages ($688$ with reviews).
        \textit{Stage~1} calculates the average rating across all reviews, $\bar{S}^{\text{pool}}_{g,t}$, to show the overall pattern.
        \textit{Stage~2} gives each garage equal weight, $\bar{S}^{\text{norm}}_{g,t}$, so that garages with more reviews do not dominate the results.
        \textit{Stage~3} identifies general five-star praise ($65.2\%$ of reviews) and flags possible review-solicitation campaigns ($C_i=1$), supported by statistical tests for unusual bursts of reviews.
        \textit{Stage~4} reads beyond the scores: without access to star ratings, it classifies reviews into four levels of detail ($L_0$--$L_3$) and identifies mentions of repair quality ($\mathcal{V}_1$), parts and billing ($\mathcal{V}_2$), delays and logistics ($\mathcal{V}_3$), and insurer--appraiser interactions ($\mathcal{V}_4$).
        We then use the reviews classified as substantive ($L\geq2$) to calculate the Star-Blind Operational Rating, $\bar{s}^{(L\geq2)}_i$.
        The Goodhart Distortion Index, $\mathrm{GDI}_i$, measures the extent to which the garage's overall average rating exceeds this substantive-review average.
        The text classification is checked against two human annotators working independently and an LLM, all without access to review metadata ($N=120$, $\kappa_w=0.82$--$0.85$).}
        \label{fig:framework_overview}
    \end{figure*}

We develop a four-stage framework to examine this gap (see Figure~\ref{fig:framework_overview}). First, we calculate average ratings across all reviews to establish the overall pattern. Second, we give each provider equal weight so that garages with more reviews do not dominate comparisons between networks. Third, we flag patterns that may indicate review-solicitation campaigns, such as clusters of five-star reviews that are short or say little about the repairs. Fourth, we classify reviews into four levels of detail (\(L_0\)--\(L_3\)), based on their length and what they say about the repair process, without using their star ratings. This step separates general praise from detailed accounts of repair quality, replacement parts, delays and logistics, and insurer--appraiser interactions. We then calculate the Goodhart Distortion Index (GDI) for each provider by subtracting the average rating in substantive reviews from the overall average rating. The index measures the size of this gap.

Our dataset contains $135{,}372$ unique customer reviews of $731$ garages and bodyshops in Israel, $688$ of which have at least one review. We collected the complete public review histories of these providers in November 2026, covering three major insurance networks and a comparison group outside those networks.

One insurer gives $80.3\%$ of its active contracted garages a score of $9$ or $10$ out of $10$. However, these scores are only weakly related to the ratings customers give when describing their repairs in detail (Spearman $\rho = 0.28$, $95\%$ CI $[0.16, 0.39]$). Across the dataset, $71.1\%$ of reviews give five stars but provide little specific detail. Within insurer networks, overall ratings exceed the ratings given in substantive reviews by $0.67$--$0.83$ stars, compared with $0.57$ stars in the comparison group. The difference is also larger for garages that serve more of the three insurers.

We also find unusual bursts of reviews at $42$--$46\%$ of contracted garages. Almost all reviews posted during these bursts give five stars. Moreover, a disproportionate share of these reviews comes from reviewers with few Google reviews in total and is posted during working hours. These patterns suggest possible review-solicitation campaigns. Reviews posted during such periods accounted for $15$--$17\%$ of all five-star reviews in 2025--2026. In 2026, reviews of contracted garages averaged $4.59$ stars. At the same time, among their reviews describing the repairs in detail, $21.8\%$ rated them only 1 or 2 stars. Customers reading only the overall score would therefore miss a substantial share of the dissatisfaction reported in detailed reviews.

This study contributes to research on online ratings in four ways. First, it shows where insurer-published scores and public ratings fall short of reflecting customers' reported repair experiences in networks where insurers pay for the service. Second, it offers a novel framework for: (a) examining these differences by giving providers equal weight; (b) detecting review bursts that may indicate solicitation; and (c) classifying how much detail reviews provide without using their star ratings. Third, it draws on Goodhart's law and principal--agent theory to explain why these gaps may arise~\cite{bernheim1986common,holmstrom1991multitask,strathern1997ratings}, while recognizing that the observed patterns do not establish the incentives or actions behind them.
Fourth, it contributes a pseudonymized dataset linking review-level ratings and derived labels for $135{,}372$ reviews to insurer network rosters and published quality scores, together with our lexicons, validation annotations, and code. The findings suggest that assessing a provider requires looking beyond the average score to understand which experiences the reviews describe, especially when customers cannot easily judge the quality of the work.

The remainder of the paper is organized as follows: Section~\ref{sec:related} reviews the theoretical foundations and related literature on online reviews, rating manipulation under Goodhart's law, and AI-based text analysis. Section~\ref{sec:methods} presents our general four-stage auditing framework, the statistical burst test, and the metadata-blinded validation protocol. Section~\ref{sec:expirments} describes the dataset construction, data-driven parameter selection, and validation setup. Section~\ref{sec:results} presents the obtained results. Section~\ref{sec:disscussion} discusses the theoretical and practical implications and addresses the study's limitations, and Section~\ref{sec:conclusions} presents our conclusions and directions for future work.

\section{Related Work}
\label{sec:related}
This section reviews three areas of research relevant to our study. Section~\ref{sec:related_online_rep} examines what online ratings can tell consumers when service quality is difficult to assess. Section~\ref{sec:review_manipulation} considers how manipulation, requests for reviews, and efforts to improve performance scores can shape customer feedback. Lastly, Section~\ref{sec:review_text} explores how analyzing review text can reveal which aspects of a service customers describe and the level of detail they provide.

\subsection{Online Reputation in Credence Service Markets}
\label{sec:related_online_rep}
Online reputation systems help consumers evaluate providers when service quality is uncertain~\cite{dellarocas2003digitization}. However, their informational value depends on both what customers can assess and whose experiences appear in the reviews. Reviewers are self-selected, and customers with extreme evaluations are often more likely to contribute feedback~\cite{schoenmueller2020polarity}. Consequently, aggregate ratings reflect a selected set of reported experiences rather than a direct measure of provider quality. This distinction is especially important in credence service markets, where customers may struggle to determine whether a service was necessary or properly delivered even after purchase~\cite{dulleck2006credence,darby1973free}.

Automotive repair illustrates this challenge. Customers can assess communication, courtesy, and perceived timeliness more readily than the adequacy of a diagnosis or the quality of hidden repairs. Research in this setting shows why customer satisfaction and technical performance need not coincide. Schneider~\cite{schneider2012agency} documented both undertreatment and overtreatment in undercover garage visits and found that presenting customers as potential repeat clients does not significantly improve outcomes. In vehicle emissions inspections, Hubbard \cite{hubbard2002experts} observed that customers are more likely to return to providers where their vehicles previously passed. These findings suggest that reputational incentives depend on the outcomes customers observe and reward. Applied to online reviews, they motivate distinguishing favorable assessments of the service encounter from accounts that provide specific information about repair execution.

Insurance-contracted repair networks extend this problem by separating payment from service consumption. The insurer negotiates reimbursement and directs repair volume. At the same time, the policyholder experiences the repair and its consequences. Common-agency theory helps explain the competing demands placed on providers serving multiple principals~\cite{bernheim1986common}, and multitask agency theory explains how incentives can favor readily measured activities over harder-to-monitor dimensions~\cite{holmstrom1991multitask}. In this setting, insurer scores, public star ratings, and detailed repair narratives may capture different aspects of provider performance. Our study examines these differences by comparing summary ratings with repair-specific customer accounts across providers inside and outside the studied insurer networks.

\subsection{Review Manipulation, Solicitation, and Performance Targets}
\label{sec:review_manipulation}
The economic value of reputation creates incentives to influence public feedback. Mayzlin et al.~\cite{mayzlin2014promotional} compared hotel reviews across platforms with different posting requirements and discovered patterns consistent with promotional reviewing. Luca and Zervas~\cite{luca2016fake} showed that suspicious Yelp reviews vary with businesses' reputational and competitive incentives. This literature establishes that review manipulation can respond to economic pressures, but its findings concern specific forms of suspected or documented deception.

Review solicitation raises a different measurement issue because it alters customer participation, potentially skewing the results. Askalidis et al.~\cite{askalidis2017biases} examined how retailer invitations affect selection and social-influence biases in review systems. Karaman~\cite{karaman2021solicitations} observed that solicitation can improve representativeness by increasing participation among customers with moderate experience. Marinescu et al.~\cite{marinescu2021incentives} similarly showed that incentives can reduce the extremity of employer reviews. These findings motivate an examination of whom a solicitation process reaches, when feedback is collected, and which aspects of service it captures. In repair services, collecting feedback before defects become apparent is a plausible mechanism for the divergence between early satisfaction and subsequent repair experiences.

Goodhart's law~\cite{goodhart1975problems} and Campbell's law~\cite{campbell1979assessing} provide a broader account of how performance measures can change behavior once they become consequential targets. Related empirical evidence comes from healthcare reporting. Dranove et al. \cite{dranove2003more} observed that cardiac-surgery report cards induced both improved matching between patients and hospitals and provider selection behavior, with adverse net consequences for patient outcomes in their setting. The implication is that a performance indicator's effects depend on the behavioral responses it induces and the information it communicates.

\subsection{Text-Based Measurement of Review Content and Specificity}
\label{sec:review_text}
The review text provides information that aggregate scores cannot fully capture. Mudambi and Schuff~\cite{mudambi2010helpful} found that review depth contributes to perceived helpfulness, with effects that vary by product type. Archak et al.~\cite{archak2011pricing} extracted attribute-level information from reviews. They demonstrated that attribute-level information is relevant to consumer choice beyond numeric ratings. Tirunillai and Tellis~\cite{tirunillai2014mining} utilized topic modeling to identify and track dimensions of consumer evaluations. 

Related literature detects suspicious feedback through linguistic and behavioral signals. Jindal and Liu~\cite{jindal2008opinion} investigated opinion spam. Ott et al.~\cite{ott2011deceptive} developed methods for identifying deceptive review text. Mukherjee et al.~\cite{mukherjee2013yelp} showed that linguistic features effective on crowdsourced deceptive reviews transfer imperfectly to Yelp-filtered reviews, highlighting the importance of behavioral information and validation data. Fei et al. \cite{fei2013burstiness} exploited temporal bursts and reviewer relationships to detect potential spammers. At the same time, they recognized that bursts can also accompany genuine increases in product popularity. These findings motivate combining textual and temporal evidence without interpreting either as definitive proof of manipulation.

Aspect-based sentiment analysis explicitly separates the aspects discussed in a review from the sentiment expressed toward them~\cite{pontiki2016semeval}. More recent work evaluates large language models (LLMs) as tools for social-science text annotation~\cite{ziems2024can} and sentiment classification~\cite{krugmann2024sentiment}. These methods support increasingly detailed analysis, but classification performance remains dependent on the task and data. Moreover, accurately identifying sentiment does not establish what a review reveals about technical service delivery. A comment praising a receptionist can be correctly classified as positive, even though it provides little information about the repair itself.

\section{Methods}
\label{sec:methods}
We propose a generic auditing framework to evaluate service quality in markets where providers are affiliated with institutional networks, such as insurance companies, healthcare organizations, or franchise systems, and where public ratings are vulnerable to volume concentration and review solicitation. Formally, the method takes two primary inputs: (a) a longitudinal dataset of unstructured customer reviews and star ratings for service providers over time; and (b) an institutional roster mapping service providers to one or more contracting companies alongside any company-published quality scores. By utilizing these inputs, the framework executes entity resolution and a four-stage calculation pipeline that progressively removes aggregation bias, campaign spikes, and low-specificity rating inflation.

\subsection{Data Structure and Bipartite Network Formulation}

Let $\mathcal{P} = \{1, 2, \dots, P\}$ denote the universe of physical service providers operating within a market, and let $\mathcal{C} = \{1, 2, \dots, K\}$ denote the set of institutional contracting companies. We observe two linked datasets:

\paragraph{1. Institutional Network Roster ($\mathcal{D}_{\text{comp}}$).}
Each company $c \in \mathcal{C}$ publishes a directory of contracted providers. We perform entity resolution (matching provider names, physical addresses, and telephone numbers to canonical platform identifiers). Next, we construct a binary affiliation matrix $\mathbf{A} \in \{0, 1\}^{P \times K}$, where $A_{i,c} = 1$ if provider $i \in \mathcal{P}$ is contracted with company $c$, and $A_{i,c} = 0$ otherwise. When available, we also record the company's published internal quality score for provider $i$, denoted by $q_{i,c} \in \mathbb{R}$.

This bipartite structure partitions the provider universe into distinct groups:
\begin{itemize}
    \item \textbf{Company Network ($\mathcal{P}_c$):} The set of providers contracted with company $c$, defined as $\mathcal{P}_c = \{i \in \mathcal{P} | A_{i,c} = 1\}$.
    \item \textbf{Provider Multi-Homing Degree ($m_i$):} The number of competing institutional networks to which provider $i$ belongs, $m_i = \sum_{c \in \mathcal{C}} A_{i,c}$. This distinguishes exclusive single-network providers ($m_i = 1$) from shared multi-network providers ($m_i \ge 2$).
    \item \textbf{Out-of-Network Comparison Group ($\mathcal{P}_0$):} The comparison group of providers operating in the same geographic and service market that are not affiliated with any of the focal organizations in $\mathcal{C}$, defined as $\mathcal{P}_0 = \{i \in \mathcal{P} | m_i = 0\}$. Providers in $\mathcal{P}_0$ may include both fully independent providers and providers affiliated with smaller organizations outside $\mathcal{C}$.
\end{itemize}

\paragraph{2. Longitudinal Customer Review Dataset ($\mathcal{D}_{\text{rev}}$).}
For each provider $i \in \mathcal{P}$, we collect the complete chronological history of public customer evaluations $\mathcal{R}_i = \{r_{i,1}, r_{i,2}, \dots, r_{i,n_i}\}$. Each review $r_{i,j}$ is represented as a tuple:
\begin{equation}
    r_{i,j} = \big(s_{i,j},\; u_{i,j},\; t_{i,j}\big),
\end{equation}
where $s_{i,j} \in \{1, 2, 3, 4, 5\}$ is the numerical star rating, $u_{i,j}$ is the unstructured review text with word count $w_{i,j} = \text{words}(u_{i,j})$ (where $w_{i,j} = 0$ for rating-only posts without text), and $t_{i,j}$ is the publication timestamp mapped to discrete time periods (years) $\tau(t_{i,j}) \in \mathcal{T}$. Before aggregation, duplicate extractions are removed using unique review identifiers. Additionally, we filtered out providers outside the target service scope, such as retail car dealerships without dedicated repair operations.

To track severe customer dissatisfaction alongside average star ratings, we define for every review a binary low-rating indicator:
\begin{equation}
    d_{i,j} = \mathbb{I}\big(s_{i,j} \in \{1, 2\}\big),
\end{equation}
where $\mathbb{I}(\cdot)$ is the indicator function equal to $1$ if the condition holds and $0$ otherwise.

\subsection{Four-Stage De-Biasing and Semantic Auditing Pipeline}
Next, we analyze the datasets in four stages:
\paragraph{Stage 1: Pooled Network Aggregation.} In the first stage, we compute the standard pooled metrics that reflect the headline ratings visible on public platforms. For any provider group $g \in \mathcal{C} \cup \{0\}$ and time period $t \in \mathcal{T}$, let 
\begin{equation}
\mathcal{R}_{g,t} = \bigcup_{i \in \mathcal{P}_g} \{r_{i,j} \in \mathcal{R}_i | 
\tau(t_{i,j}) = t\}
\end{equation} 
denote the pooled set of reviews, and let $N_{g,t} = |\mathcal{R}_{g,t}|$ denote the total review volume. The \emph{Pooled Mean Star Rating} ($\bar{S}^{\text{pool}}_{g,t}$) and \emph{Pooled Low-Rating Share} ($D^{\text{pool}}_{g,t}$) weight every review equally:
\begin{equation}
    \bar{S}^{\text{pool}}_{g,t} = \frac{\sum_{r_{i,j} \in \mathcal{R}_{g,t}} s_{i,j}}{N_{g,t}} ,
    \qquad
    D^{\text{pool}}_{g,t} = \frac{\sum_{r_{i,j} \in \mathcal{R}_{g,t}} d_{i,j}}{N_{g,t}} .
\end{equation}
While $\bar{S}^{\text{pool}}_{g,t}$ and $D^{\text{pool}}_{g,t}$ capture the aggregate platform signal, they are highly sensitive to \emph{volume concentration bias}. If a small subset of large providers generates a disproportionate share of reviews, \textit{or actively solicits ratings}, their scores dominate the network-wide average.

\paragraph{Stage 2: Equal-Weighted Provider Normalization.} 
To prevent high-volume providers from distorting network comparisons, the second stage equalizes weights across providers with reviews in each period. For each provider $i \in \mathcal{P}_g$ with $n_{i,t} = |\mathcal{R}_{i,t}| > 0$ reviews in period $t$, we first calculate the provider's own mean star rating and low-rating percentage:
\begin{equation}
    \bar{s}_{i,t} = \frac{\sum_{r_{i,j} \in \mathcal{R}_{i,t}} s_{i,j}}{n_{i,t}},
    \qquad
    \bar{d}_{i,t} = \frac{\sum_{r_{i,j} \in \mathcal{R}_{i,t}} d_{i,j}}{n_{i,t}} .
\end{equation}
Let $\mathcal{P}_{g,t} = \{i \in \mathcal{P}_g : n_{i,t} > 0\}$ denote the set of providers in group $g$ with at least one review in period $t$. The \emph{$1/N$ Provider-Normalized Mean Rating} ($\bar{S}^{\text{norm}}_{g,t}$) and \emph{$1/N$ Provider-Normalized Low-Rating Share} ($D^{\text{norm}}_{g,t}$) assign an equal weight of $1 / |\mathcal{P}_{g,t}|$ to each of these providers:
\begin{equation}
    \bar{S}^{\text{norm}}_{g,t} = \frac{1}{|\mathcal{P}_{g,t}|} \sum_{i \in \mathcal{P}_{g,t}} \bar{s}_{i,t},
    \qquad
    D^{\text{norm}}_{g,t} = \frac{1}{|\mathcal{P}_{g,t}|} \sum_{i \in \mathcal{P}_{g,t}} \bar{d}_{i,t}.
\end{equation}
Comparing Stage~1 and Stage~2 reveals whether high network ratings are broad-based across providers or driven by volume concentration in a few heavily reviewed facilities.

\paragraph{Stage 3: Superficial Five-Star Filtering and Campaign Detection.}

Under Goodhart's law, in which five-star ratings became a target, a provider seeking to raise its public rating at minimal cost can solicit quick five-star evaluations at the point of service completion. Such solicited ratings are expected to show either no text, very brief generic praise (e.g., \emph{``Great service!''}), or compliments directed at front-desk hospitality rather than the core technical work.

To formalize this distinction, let $\mathcal{V}_{\text{work}}$ denote a domain-specific lexicon of service-delivery terms, comprising technical terms (e.g., bodywork, paint, repair, chassis, bumper, spare parts, mechanical components, appraiser, claim) and general service terms (e.g., garage, work, servicing). Let $k_{\text{work}}(u_{i,j}) \in \{0, 1\}$ equal $1$ if review text $u_{i,j}$ contains at least one term from $\mathcal{V}_{\text{work}}$, and $0$ otherwise. Given a minimum substantive word-count threshold $\theta_w$, we define a \emph{Superficial Five-Star Indicator} $f_{i,j}$ as:
\begin{equation}
    f_{i,j} = \mathbb{I}\Big(s_{i,j} = 5 \;\wedge\; \big(w_{i,j} < \theta_w \;\lor\; k_{\text{work}}(u_{i,j}) = 0\big)\Big).
\end{equation}
The share of superficial five-star reviews in group $g$ during period $t$ is $F_{g,t} = \frac{\sum_{r_{i,j} \in \mathcal{R}_{g,t}} f_{i,j}}{N_{g,t}} $.

Conversely, we define a \emph{Substantive Work Review Indicator} $z_{i,j}$ that retains reviews containing detailed descriptions of the service experience:
\begin{equation}
    z_{i,j} = \mathbb{I}\Big(w_{i,j} \ge \theta_w \;\wedge\; \big(k_{\text{work}}(u_{i,j}) = 1 \;\lor\; s_{i,j} < 5\big)\Big).
\end{equation}

To identify providers engaged in concentrated review solicitation, e.g., solicitation campaigns or drives during a target audit window $t^*$, we flag provider $i$ as a \emph{Campaign Anomaly} ($C_i = 1$) if its review volume in $t^*$ meets a minimum volume threshold $n_{\min}$, and its superficial five-star share reaches or exceeds a concentration threshold $\gamma \in (0, 1)$:
\begin{equation}
    C_i = \mathbb{I}\!\left(n_{i,t^*} \ge n_{\min} \;\wedge\; \frac{1}{n_{i,t^*}} \sum_{r_{i,j} \in \mathcal{R}_{i,t^*}} f_{i,j} \ge \gamma\right).
\end{equation}
All network metrics are then evaluated both on the full provider set $\mathcal{P}_g$ and on the campaign-excluded provider set $\mathcal{P}^{(-C)}_g = \{i \in \mathcal{P}_g | C_i = 0\}$.

\textit{Statistical burst validation.} The share-based rule $C_i$ relies only on what reviews say. Therefore, it cannot tell a solicitation campaign apart from a provider whose customers are genuinely satisfied and simply write short praise. Accordingly, we add an independent test based on \emph{when} reviews arrive rather than on what they say. The intuition is straightforward: when a provider asks many customers to post reviews at the same time, the number of reviews it receives jumps suddenly to a level that would be very unlikely under its normal review rate.

Formally, reviews are grouped into calendar weeks (Sunday--Saturday). For provider $i$ and week $w$, let $n_{i,w}$ denote the number of reviews posted in that week, and let
\begin{equation} 
\lambda_{i,w} = \max\!\left(0.25,\; \frac{1}{|\mathcal{W}_{i,w}|}\sum_{v \in \mathcal{W}_{i,w}} n_{i,v}\right)
\end{equation}
denote the provider's \emph{expected} weekly review count. Here $\mathcal{W}_{i,w}$ is the set of up to $26$ weeks (about six months) immediately preceding week $w$, including weeks with zero reviews and excluding weeks within the period without Google reviews (November 2023--June 2024). The floor of $0.25$ reviews per week (roughly one review per month) prevents providers with almost no review history from generating spurious bursts, and the test is applied only when at least eight valid preceding weeks are available. Under normal activity, the weekly review count is modeled as $X \sim \text{Poisson}(\lambda_{i,w})$, the standard model for counts of independent events that arrive at a stable rate. Week $w$
is flagged as a \emph{burst week} ($b_{i,w}=1$) if both
\begin{equation}
\underbrace{n_{i,w} \ge 5}_{\text{minimum volume}} \qquad\text{and}\qquad \underbrace{\Pr\!\left(X \ge n_{i,w}\right) < 10^{-3}}_{\text{improbably high for this provider}},
\end{equation}
and $b_{i,w}=0$ otherwise. The first condition ignores small fluctuations, such as three reviews in one week for a provider that usually receives none. The second condition requires that a weekly count at least as high as the one observed would occur by chance in fewer than one in $1{,}000$ weeks of normal activity. For example, for a provider that averages one review per week ($\lambda_{i,w}=1$), a week with six reviews is a burst ($\Pr(X \ge 6) \approx 0.0006$), whereas a week with five reviews is not ($\Pr(X \ge 5) \approx 0.0037$).

Importantly, burst weeks are defined solely by review volume: the star ratings, text, and reviewer characteristics of the reviews posted in those weeks play no role in their definition. This makes the following comparison a falsifiable test. If bursts reflect solicitation, burst-week reviews should be overwhelmingly five-star, written by reviewers with few
Google reviews in total (at most two), rarely written by experienced Local Guides, and posted during working hours (Sunday--Thursday, 08:00--18:00, the Israeli working week). If bursts instead reflect organic surges (e.g., following media attention or a local event), burst-week reviews should resemble the provider's other reviews, with mixed ratings and
ordinary reviewers. We therefore compare these characteristics between burst-week reviews and all other reviews of the same providers.

\paragraph{Stage 4: Star-Blind Semantic Decomposition and the Goodhart Distortion Index.} The substantive indicator $z_{i,j}$ introduced in Stage 3 helps identify detailed customer complaints, but its restriction to reviews with $s_{i,j}<5$ treats five-star and lower-rated reviews differently. Stage 4 removes this rating-dependent criterion by classifying review specificity based solely on textual information. The same criteria, therefore, apply to both favorable and unfavorable reviews. This design avoids directly conditioning specificity on the outcome of interest, although it does not eliminate differences in who writes detailed reviews.

\textit{1. Operational Concept Taxonomy.} We distinguish between interpersonal service impressions and descriptions of operational service delivery. The operational taxonomy comprises $D=4$ channels, each represented by a concept vocabulary $\mathcal{V}_m$:
\begin{enumerate}
    \item \textbf{Technical execution ($\mathcal{V}_1$):}
    The primary repair task, including workmanship, technical accuracy, and the durability of the reported outcome.
    
    \item \textbf{Parts and billing integrity ($\mathcal{V}_2$):}
    The quality or authenticity of replacement parts and materials, as well as charges and billing disputes.
    
    \item \textbf{Timeliness and logistics ($\mathcal{V}_3$):}
    Repair duration, scheduling, communication responsiveness, vehicle handover, and replacement-vehicle arrangements.
    
    \item \textbf{Insurer and appraiser interactions ($\mathcal{V}_4$):}
    Repair authorization, appraiser decisions, coverage terms, co-payments, and interactions with the contracting insurer.
\end{enumerate}

A separate vocabulary, $\mathcal{V}_{\mathrm{periph}}$, captures interpersonal impressions such as reception courtesy, hospitality, and waiting-area amenities. Generic superlatives are represented by $\mathcal{V}_{\mathrm{sup}}$. These expressions may describe meaningful aspects of the customer experience, but they do not by themselves establish repair-process specificity.

Let $\mathcal{V}_{\mathrm{core}} = \bigcup_{m=1}^{D}\mathcal{V}_m$ denote the operational vocabulary. For review text $u_{i,j}$, let $M(u_{i,j})$ denote the number of lexicon entries of $\mathcal{V}_{\mathrm{core}}$ that occur in the text. Repeated mentions of the same entry are counted once; an entry that is listed in two channel vocabularies contributes once per vocabulary.

\textit{2. Star-Blind Specificity Levels ($L_0$--$L_3$).} Each review receives an ordinal specificity label
$L(u_{i,j})\in\{0,1,2,3\}$ based on its word count $w_{i,j}$ and operational concept count $M(u_{i,j})$. Given length thresholds $\theta_0<\theta_1<\theta_2$, we define:

    \begin{equation}
        L(u_{i,j}) =
        \begin{cases}
            0, & w_{i,j} < \theta_0, \\[3pt]
            3, & w_{i,j} \ge \theta_2 \ \land\ M(u_{i,j}) \ge 2, \\[3pt]
            2, & w_{i,j} \ge \theta_1 \ \land\ M(u_{i,j}) \ge 1 \ (\text{if } L \neq 3), \\[3pt]
            1, & \text{otherwise}.
        \end{cases}
    \end{equation}

Here, $L_0$ identifies empty or very short reviews; $L_1$ identifies reviews that do not meet the criteria for a substantive operational account; $L_2$ identifies operationally specific accounts; and $L_3$ identifies longer accounts containing multiple operational concepts. Reviews with $L\ge 2$ constitute the high-specificity subset.

Neither the star rating nor the sentiment of a review enters this classification. A five-star review and a one-star review must therefore meet identical length and concept criteria to qualify as high-specificity accounts. The resulting labels measure textual specificity rather than the accuracy of the review or the objectively verified quality of the repair.

\paragraph{3. Goodhart Distortion Index ($\text{GDI}_i$).}
In simple terms, the \emph{Goodhart Distortion Index} measures how far a provider's headline star rating sits above the rating given by customers who describe the service performed. To calculate it, we consider each provider $i$ with at least $n_{\text{spec}}$ detailed operational reviews $\mathcal{R}^{(L\ge 2)}_i = \{r_{i,j} \in \mathcal{R}_i: L(u_{i,j}) \ge 2\}$ and compute its \emph{Star-Blind Operational Rating}---the average star rating among only those reviews that describe specific operational work:

\begin{equation}
    \bar{s}^{(L\ge 2)}_i = \frac{\sum_{r_{i,j} \in \mathcal{R}^{(L\ge 2)}_i} s_{i,j}}{\big|\mathcal{R}^{(L\ge 2)}_i\big|} .
\end{equation}
    We then define the provider's \emph{Goodhart Distortion Index} ($\text{GDI}_i$) as the simple difference between its overall rating across all collected reviews, $\bar{s}_i$, and its operational rating:
    \begin{equation}
        \text{GDI}_i = \bar{s}_i - \bar{s}^{(L\ge 2)}_i.
    \end{equation}
    The interpretation of $\text{GDI}_i$ is straightforward:
    \begin{itemize}
        \item \textbf{Zero Distortion ($\text{GDI}_i \approx 0$):} Customers who write detailed accounts of the core technical work give the provider roughly the same star rating as customers who leave quick, one-line ratings. The headline score is consistent with the experiences reported in detailed accounts.
        \item \textbf{Positive Distortion ($\text{GDI}_i > 0$):} The provider's headline rating is higher than its operational rating because a large volume of low-specificity five-star reviews ($L \in \{0, 1\}$) masks lower ratings in detailed evaluations ($L \in \{2, 3\}$). Because detailed reviews tend to be more critical in all review settings, a moderately positive $\text{GDI}_i$ is expected even without solicitation; differences in $\text{GDI}$ between groups of providers are therefore more informative than its level.
    \end{itemize}

    \noindent\textbf{Why This Metric Is Important (Illustrative Examples).}
    Relying solely on the raw average rating $\bar{s}_i$ makes it difficult to distinguish genuine operational excellence from reputation management:
    \begin{enumerate}
        \item \emph{Distinguishing Look-Alike Providers:} Consider two service providers, Provider~A and Provider~B, that both display an identical $4.5\star$ headline rating out of $100$ reviews. At Provider~A, both brief comments and detailed operational narratives average $4.5\star$, yielding $\text{GDI}_A = 4.5 - 4.5 = 0.0\star$. At Provider~B, $80$
        customers who were asked at the front desk to ``leave a quick five-star rating'' post textless $5.0\star$ reviews ($L_0$), while the $20$ customers who write detailed accounts of the actual technical work ($L_2\text{--}L_3$) give an average of only $2.5\star$. Although Provider~B displays the same $4.5\star$ headline rating ($\frac{80 \times 5.0 +
        20 \times 2.5}{100} = 4.5\star$), its Goodhart Distortion Index is $\text{GDI}_B = 4.5 - 2.5 = +2.0\star$, exposing service failures that review dilution hides.
        \item \emph{Detecting ``Front-Desk Cushioning'' in Credence Services:} In technical domains (such as healthcare clinics, legal services, or repair facilities), customers cannot immediately verify technical workmanship at the moment of checkout, but they do experience immediate reception courtesy (e.g., a polite greeting or a cup of coffee). By
        soliciting reviews at handover, a provider can accumulate dozens of genuine-sounding $5\star$ reviews praising front-desk hospitality ($L_1$). When latent technical defects emerge days or weeks later, the resulting detailed $1\star$ complaints ($L_3$) are outnumbered in the raw average $\bar{s}_i$, whereas $\text{GDI}_i$ quantifies
        this divergence.
        \item \emph{Auditing Institutional Networks:} Comparing the average $\text{GDI}_i$ across contracting organizations ($\mathcal{P}_c$) versus the independent market baseline ($\mathcal{P}_0$) indicates whether rating divergence is systematically larger inside institutional networks, a pattern consistent with (but not proof of) target-driven rating management.
    \end{enumerate}

\paragraph{4. Multi-Channel Failure Attribution.} Within the high-specificity review set $\mathcal{R}^{(L\ge 2)}_i$, negative or mixed evaluations ($s_{i,j} \le 3$) are mapped to binary channel indicators $\phi^{(m)}_{i,j} \in \{0, 1\}$ for each operational dimension $m \in \{1, \dots, D\}$ according to concept matches in $\mathcal{V}_m$ (for $\mathcal{V}_1$, a match on either a workmanship-defect term or a technical-process term). Unlike the specificity levels, channel attribution therefore conditions on the star rating, and channel shares are reported as the share of all high-specificity reviews that are negative or mixed and mention the channel. Averaging $\phi^{(m)}_{i,j}$ across providers in group $g$ yields the structural failure profile of each institutional network.

\subsection{Statistical Inference}
\label{sec:inference}
Provider-level comparisons are reported with $95\%$ percentile bootstrap confidence intervals ($20{,}000$ resamples of providers). Differences between two groups are bootstrapped by resampling each group independently. Because larger providers offer more opportunities to detect bursts, we compare burst prevalence between contracted and comparison garages with a logistic regression that controls for a bodyshop indicator and the logarithm of each provider's non-burst review volume.

\subsection{Blind Human-in-the-Loop and LLM Validation Protocol}
\label{sec:validation_protocol}

Because automated semantic classification relies on predefined concept structures, a rigorous auditing methodology requires external validation to verify that the extracted specificity levels $L(u_{i,j})$ and operational channels $\phi^{(m)}_{i,j}$ accurately reflect human and expert judgment. To limit confirmation bias, we use a metadata-blinded triangulation protocol combining human annotation with an independent Large Language Model (LLM) annotator:
\begin{enumerate}
    \item \textbf{Stratified Blind Sampling:} We draw a stratified random subsample of reviews $\mathcal{R}_{\text{val}} \subset \mathcal{D}_{\text{rev}}$ balanced across the automated specificity tiers ($L_0, L_1, L_2, L_3$). All identifying metadata, including the numerical star rating $s_{i,j}$, provider name, geographic location, and institutional network membership $\mathbf{A}_i$, are stripped from each record, leaving only the raw review text $u_{i,j}$.
    \item \textbf{Independent Human and Zero-Shot LLM Annotation:} Two human annotators, working independently through the same blind annotation interface, and an independent zero-shot LLM judge are presented exclusively with $u_{i,j}$ and instructed to classify: (i) whether the review contains substantive operational details versus generic/interpersonal commentary ($L \ge 2$ vs.\ $L \le 1$), (ii) the fine-grained specificity tier $L \in \{0, 1, 2, 3\}$, and (iii) the active operational channels $m \in \{1, \dots, D\}$.
    \item \textbf{Inter-Annotator Agreement ($\kappa$ and $F_1$):} Concordance between the automated classifier, the independent LLM judge, and human annotations is quantified using accuracy, $F_1$, Cohen's kappa \cite{cohen1960coefficient}, and quadratic-weighted kappa for the ordinal tiers \cite{cohen1968weighted}:
    \begin{equation}
        \kappa = \frac{p_o - p_e}{1 - p_e},
    \end{equation}
    where $p_o$ denotes the empirical proportion of observed agreement across $\mathcal{R}_{\text{val}}$ and $p_e$ denotes the expected proportion of agreement under statistical independence. Because the sample is stratified by automated tier, we also re-weight per-tier agreement using the corpus tier distribution to estimate population-level precision and recall. Agreement among the three independent annotators is summarized with Fleiss' $\kappa$ \cite{fleiss1971measuring}.
\end{enumerate}

\section{Experimental Setup and Validation}
\label{sec:expirments}
To empirically evaluate our four-stage auditing framework, we apply it to a longitudinal dataset of automotive repair garages and collision bodyshops in Israel, spanning three major insurance company networks and an independent market comparison group. In this section, we describe the dataset construction, detail how the domain lexicons are instantiated, provide the empirical justification for all threshold parameters, and describe our metadata-blinded human and LLM validation benchmark.

\subsection{Dataset Construction}
The Israeli automotive repair market offers a well-suited setting for studying rating divergence in institutional networks for three reasons. First, major insurers publicly list their contracted garages and steer policyholders toward them through arrangement benefits such as lower deductibles, direct insurer billing, and replacement vehicles. At the same time, drivers may still use out-of-network garages. Second, a few national insurers operate large networks within a compact geography, which allows nationwide mapping of single-network and multi-homing providers, and one of them publishes an internal quality score for each contracted garage. Third, Google Maps hosts public reviews for nearly all garages in our rosters, so a single platform provides comparable review histories across networks. The observation period also includes the war that began in October 2023; Google Maps shows no reviews for any garage in our data between November 2023 and June 2024, which we account for when interpreting temporal patterns.

\paragraph{1. Institutional Network Roster ($\mathcal{D}_{\text{comp}}$).}
We collected the official contracted body shop directories published by three of Israel's largest automotive insurers: $\mathcal{C} = \{\text{Harel}, \text{The Phoenix},$ $\text{Clal}\}$. To establish an out-of-network comparison group ($\mathcal{P}_0$), we also drew a random geographic sample of licensed garages and bodyshops operating in the same municipalities that do not appear on the contracted rosters of any of these three insurers. Facilities in $\mathcal{P}_0$ hold no contracts with the three focal insurers in $\mathcal{C}$, although some may hold agreements with smaller insurers outside $\mathcal{C}$. The comparison group also differs in composition: only $5\%$ of its active facilities are dedicated bodyshops, compared with $72$--$78\%$ in the three networks. We therefore report like-for-like comparisons among non-bodyshop garages alongside the network-level results.

Using automated entity resolution, matching facility 
names, street addresses, municipal codes, and telephone numbers to canonical Google Maps Place identifiers, followed by manual verification of every roster entry that shared a telephone number with another entry ($36$ groups) or lacked a confident Google match ($61$ entries), and filtering out non-automotive entities, we obtained a master roster of $P = 731$ distinct physical repair facilities ($35$ duplicate roster entries were merged). Because many body shops contract with more than one insurer simultaneously (multi-homing, $m_i = \sum_{c \in \mathcal{C}} A_{i,c}$), the $731$ providers partition into:
\begin{itemize}
    \item \textbf{By Contracting Organization ($\mathcal{P}_c$):} $360$ facilities affiliated with Harel ($299$ active with $\ge 10$ reviews), $271$ with The Phoenix ($223$ active), $254$ with Clal ($230$ active), and $144$ out-of-network comparison facilities in $\mathcal{P}_0$ ($133$ active).
    \item \textbf{By Multi-Homing Degree ($m_i$):} Among the $612$ active providers with at least $10$ reviews, $133$ are outside the three focal networks ($m_i = 0$), $265$ affiliate with a single focal insurer ($m_i = 1$), $155$ affiliate with two focal insurers ($m_i = 2$), and $59$ contract with all three insurers ($m_i = 3$).
    \item \textbf{Company-Published Internal Quality Scores ($q_{i,c}$):} For Harel-contracted facilities, the directory publishes an internal quality score $q_{i,\text{Harel}} \in [1, 10]$, which the insurer describes as reflecting customers' service experiences \cite{harelGarageDirectory}; $14$ active Harel facilities have no published score.
\end{itemize}

\paragraph{2. Longitudinal Customer Review Corpus ($\mathcal{D}_{\text{rev}}$).}
For every facility with a Google Maps listing, we collected its complete public review history in November 2026, without a per-facility cap. For each of the $679$ facilities with a reported Google review count, the collected history contains at least $90\%$ of the reviews Google reports. After removing duplicate records via unique review identifiers and $273$ residual car-sales reviews, the corpus comprises $135{,}372$ unique customer reviews of $688$ facilities, posted between April 2012 and November 2026 ($130{,}318$ in 2018--2026; $207{,}243$ group-linked observations, including the comparison group, when multi-homing facilities are counted once per network). Each record includes the numerical rating $s_{i,j} \in \{1, \dots, 5\}$, the full review text $u_{i,j}$ (predominantly in Hebrew, with a small subset in English), the publication timestamp $t_{i,j}$, any owner response, and the reviewer's total number of Google reviews. No reviews exist for November 2023--June 2024; statistics labeled ``2024'' therefore cover July--December 2024 only.

\subsection{Automotive Domain Instantiation of Operational Channels}

To instantiate the general service concept taxonomy from Section~\ref{sec:methods}, we constructed bilingual (Hebrew and English) concept lexicons covering the four core operational channels ($\mathcal{V}_1\text{--}\mathcal{V}_4$) and peripheral interpersonal courtesy ($\mathcal{V}_{\text{periph}}$) (see Table~\ref{tab:appendix_vocabulary}):
\begin{enumerate}
    \item \textbf{Core Technical Execution ($\mathcal{V}_1$ -- Workmanship):} Terms describing bodywork, collision repair, and mechanical execution, including paint and color-shade matching, peeling paint, scratches, panel gaps, chassis/tin straightening, bumper/door/hood assembly, mechanical diagnostics, recurring faults, leaks, rattles, and post-repair defects.
    \item \textbf{Input and Billing Integrity ($\mathcal{V}_2$ -- Parts \& Honesty):} Terms referencing original manufacturer (OEM) versus cheap aftermarket or salvaged replacement parts, unperformed part replacements, invoice inflation, and billing dishonesty.
    \item \textbf{Timeliness and Service Logistics ($\mathcal{V}_3$ -- Turnaround \& Communication):} Terms capturing repair duration, multi-day or multi-week delays, missed delivery deadlines, lack of telephone/WhatsApp updates, towing logistics, and replacement-car availability.
    \item \textbf{Institutional and Third-Party Payer Friction ($\mathcal{V}_4$ -- Insurer \& Appraiser):} Terms explicitly referencing the insurance company, network arrangement (\emph{hesder}), claims adjusters, appraisers (\emph{shamai}), policy coverage, and deductible/co-payment charges.
    \item \textbf{Peripheral Interpersonal Courtesy ($\mathcal{V}_{\text{periph}}$):} Terms praising front-desk receptionists, secretaries, office hospitality, waiting-room coffee, smiles, general kindness, or standalone one-word superlatives (e.g., ``champions,'' ``number~1,'' ``perfect'').
\end{enumerate}

\subsection{Data-Driven Parameter Selection}

To avoid arbitrary parameters' values, we derive each parameter directly from the empirical quartiles ($Q_1$: 25th percentile, $Q_2$: median, $Q_3$: 75th percentile) of our dataset.

\paragraph{1. Word-Length Thresholds.}
We first partition all text-bearing reviews into two groups based on whether they match any operational concept from $\mathcal{V}_{\text{core}}$: (i)~\emph{non-operational reviews} ($M(u_{i,j}) = 0$, $n = 71{,}598$) and (ii)~\emph{operational reviews} ($M(u_{i,j}) \ge 1$, $n = 16{,}594$). Comparing their word-count distributions yields a clear
separation:
\begin{itemize}
    \item \textbf{Non-operational reviews ($M = 0$):} $Q_1 = 4$ words, Median ($Q_2$) $= 7$ words, and $Q_3 = 14$ words (with pure front-desk courtesy reviews averaging $14.6$ words).
    \item \textbf{Operational reviews ($M \ge 1$):} $Q_1 = 16$ words, Median ($Q_2$) $= 29$ words, and $Q_3 = 53$ words (with multi-concept reviews, $M = 2$, having a median of $35$ words).
\end{itemize}
From these empirical statistics, the three length thresholds follow directly:
\begin{enumerate}
    \item \textbf{Minimal Cutoff ($\theta_0 = 5$ words):} Across the full corpus of $135{,}372$ reviews, $52.5\%$ contain fewer than $5$ words (median $= 4$ words), and the first quartile of non-operational text is $Q_1 = 4$ words. Setting $\theta_0 = 5$ therefore isolates the shortest half of the corpus---empty or slogan-like ratings
    ($L_0$).
    \item \textbf{Substantive Cutoff ($\theta_1 = \theta_w = 15$ words):} Three-quarters of non-operational reviews contain $\le 14$ words ($Q_3 = 14$), whereas three-quarters of operational reviews contain $\ge 16$ words ($Q_1 = 16$). We set $\theta_1 = \theta_w$ to the exact midpoint separating these two quartiles:
   \begin{equation}
    \begin{aligned}
    \theta_1 = \theta_w
        &= \frac{Q_3(w \mid M = 0) + Q_1(w \mid M \ge 1)}{2} \\
        &= \frac{14 + 16}{2} = 15 \text{ words}.
    \end{aligned}
    \end{equation}
    which is also close to the mean length of pure front-desk courtesy reviews ($14.6$ words).
    \item \textbf{Detailed Multi-Concept Cutoff ($\theta_2 = 30$ words):} 
    Among operational reviews ($M \ge 1$), the median length is $Q_2 = 29$ words (and $35$ words for $M = 2$). Rounding to $\theta_2 = 30$ words places the length cutoff for detailed multi-issue accounts ($L_3$) at the median operational review; $L_3$ additionally requires
    $M \ge 2$.
\end{enumerate}

\paragraph{2. Volume and Campaign Thresholds ($t^* = 2026$, $n_{\min} = 10$, $\gamma = 0.75$, $n_{\text{spec}} = 3$).}
We set the target campaign audit window to $t^* = 2026$, the terminal (January--November) year of our observation period, with $19{,}923$ reviews, the second-highest annual volume in the corpus despite covering only eleven months. We then set the provider-level thresholds as follows:
\begin{enumerate}
    \item \textbf{Minimum Provider Volume ($n_{\min} = 10$ reviews):} 
    The median review volume in $t^*$ among active garages is $10$ reviews. Setting $n_{\min} = 10$ restricts campaign screening to providers with at least typical annual volume, for which a superficial share is not dominated by
    small-sample noise ($313$ providers qualify).
    
    \item \textbf{Campaign Superficial-Share Cutoff ($\gamma = 0.75$):} A provider is flagged if at least three out of four of its 2026 reviews are superficial five-star reviews. This level is fixed from the pre-campaign period: it equals the 75th percentile of provider-year superficial shares in 2018--2023, so only one in four providers reached it in a typical earlier year. In 2026, $63$ of the $313$ eligible providers are flagged. We report results for $\gamma \in \{0.55, 0.65, 0.75\}$.
  
    \item \textbf{Minimum Specific Sample ($n_{\text{spec}} = 3$ reviews):} Requiring at least $3$ specific reviews ($L \ge 2$) per garage prevents a single detailed review from determining a provider's operational rating ($\bar{s}^{(L\ge 2)}_i$); $80\%$ of active providers meet this requirement.
\end{enumerate}

Table~\ref{tab:parameter_settings} summarizes the final parameter values, how each was calculated, and its meaning in the pipeline.

\subsection{Metadata-Blinded Human and LLM Validation Setup}

To evaluate the external validity of our automated Stage~4 specificity classifier ($L_0\text{--}L_3$), we implement the metadata-blinded triangulation protocol defined in Section~\ref{sec:validation_protocol} using the following experimental design:
\begin{enumerate}
    \item \textbf{Stratified Metadata-Stripped Evaluation Set ($\mathcal{R}_{\text{val}}$):} We draw a stratified random subsample of $N = 120$ reviews ($30$ reviews from each automated specificity tier $L_0, L_1, L_2, L_3$, corresponding to $60$ non-substantive reviews with $L \le 1$ and $60$ substantive reviews with $L \ge 2$). From every review record, we strip all identifying metadata, including the numerical star rating $s_{i,j}$, garage name, municipal location, publication date $t_{i,j}$, and insurance network membership $\mathbf{A}_i$, retaining only an anonymized sample identifier and the raw review text $u_{i,j}$ in randomized order.
    \item \textbf{Independent Zero-Shot LLM Judge:} We use Gemini~4 Hydrogen (released November 2026) in an isolated, zero-shot evaluation session with deterministic decoding and no access to the ground-truth dataset or automated lexicon rules. For each anonymized review text $u_{i,j}$, the model independently assigns the ordinal specificity score $L \in \{0, 1, 2, 3\}$, the binary substantiveness indicator ($L \ge 2$ vs.\ $L \le 1$), and the four operational channel indicators ($\mathcal{V}_1\text{--}\mathcal{V}_4$).
     \item \textbf{Human-in-the-Loop Blind Annotation Interface:} In parallel, two human annotators independently evaluate the metadata-stripped review texts through a dedicated blind annotation interface that displays only $u_{i,j}$ (without star ratings, provider names, or automated/LLM predictions).\footnote{Annotator~1 is the author; Annotator~2 is an independent annotator who was not otherwise involved in the study.} Each annotator records an independent specificity tier ($L_0\text{--}L_3$), the binary substantiveness classification, and the operational topics mentioned ($\mathcal{V}_1\text{--}\mathcal{V}_4$), without seeing the other annotator's labels. Concordance across the automated classifier, the two human annotators, and the Gemini~4 Hydrogen judge is then evaluated in Section~\ref{sec:results} using accuracy, precision, recall, $F_1$, Cohen's $\kappa$, quadratic-weighted $\kappa_w$, and Fleiss' $\kappa$.
\end{enumerate}
The benchmark validates the specificity tiers, which determine $\bar{s}^{(L\ge 2)}_i$ and the GDI. It does not separately validate failure-channel attribution: the automated channel indicators are defined only for reviews with $s_{i,j} \le 3$ (Section~\ref{sec:methods}), whereas the blind annotators, who do not see ratings, mark whether a topic is mentioned, and only $17$ of the $120$ benchmark reviews carry three stars or fewer.

\section{Results}
\label{sec:results}

This section reports the empirical results following the sequence of our methodology (Section~\ref{sec:methods}). We first present the overall and longitudinal rating distributions under Stage~1 (pooled aggregation) and Stage~2 ($1/N$ provider normalization), followed by the comparison between company-published internal scores ($q_{i,c}$) and customer review ratings. We then report the Stage~3 results after filtering superficial five-star evaluations and excluding campaign-flagged providers ($\mathcal{P}_g$ vs.\ $\mathcal{P}^{(-C)}_g$), including their spatial distribution across the country and the statistical burst evidence for solicitation campaigns. Next, we present the Stage~4 star-blind operational ratings ($\bar{s}^{(L\ge 2)}_i$), the Goodhart Distortion Index ($\text{GDI}_i$) across networks and multi-homing tiers ($m_i$), and the empirical distribution of operational failure channels ($\mathcal{V}_1\text{--}\mathcal{V}_4$). Finally, we report the three-way concordance metrics from our metadata-blinded human and LLM validation benchmark.

\subsection{Stages 1 and 2: Overall and Longitudinal Rating Distributions}

\begin{figure*}[htbp]
    \centering
    \includegraphics[width=\textwidth]{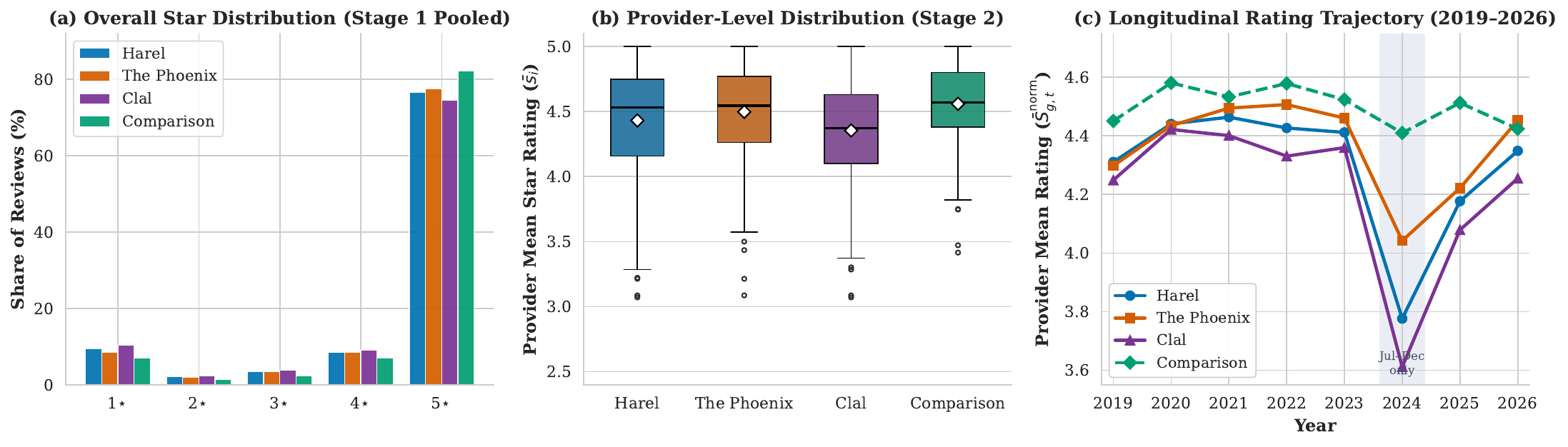}
    \caption{Stages~1 and~2 Overall and Longitudinal Rating Distributions: (a)~Stage~1 pooled star-rating distribution ($1\star\text{--}5\star$) by provider group; (b)~Stage~2 boxplot of provider-level mean ratings ($\bar{s}_i$), with group means indicated by white diamonds; and (c)~Annual trajectory of Stage~2 provider-normalized mean ratings ($\bar{S}^{\text{norm}}_{g,t}$) from 2019 to 2026. The shaded 2024 band covers July--December only, because Google Maps shows no reviews between November 2023 and June 2024.}
    \label{fig:overall_temporal}
\end{figure*}

Figure~\ref{fig:overall_temporal} displays the empirical distribution of star ratings across the three insurance networks (Harel, The Phoenix, and Clal) and the out-of-network comparison group ($\mathcal{P}_0$) under Stage~1 and Stage~2, along with the annual trajectory of provider-normalized ratings from 2019 to 2026. Table~\ref{tab:longitudinal_trends} reports the corresponding annual values.

As shown in Figure~\ref{fig:overall_temporal}(a), the pooled star-rating distribution exhibits a pronounced J-shaped distribution across all four groups. Five-star evaluations represent $74.5\%\text{--}82.3\%$ of all observations, one-star evaluations account for $7.0\%\text{--}10.3\%$, and intermediate ratings ($2\star, 3\star, 4\star$) combined account for $10.8\%\text{--}15.2\%$. Under Stage~1 pooled aggregation (Table~\ref{tab:four_stage_network}, Panel~A), overall mean ratings $\bar{S}^{\text{pool}}_g$ equal $4.41\star$ in Harel ($D^{\text{pool}}_g = 11.5\%$), $4.44\star$ in The Phoenix ($10.6\%$), $4.35\star$ in Clal ($12.6\%$), and $4.56\star$ in the comparison group $\mathcal{P}_0$ ($8.3\%$).

When providers are weighted equally under Stage~2 ($1/N$ normalization, Figure~\ref{fig:overall_temporal}(b)), the group mean rating $\bar{S}^{\text{norm}}_g$ changes little: $4.42\star$ in Harel, $4.49\star$ in The Phoenix, $4.32\star$ in Clal, and $4.55\star$ in the comparison group. The $1/N$ provider-normalized low-rating share $D^{\text{norm}}_g$ is $11.6\%$ in Harel, $10.2\%$ in The Phoenix, $13.9\%$ in Clal, and $8.6\%$ in $\mathcal{P}_0$. Network-level ratings are therefore not driven by a few heavily reviewed facilities, and the comparison group has the highest headline ratings under both weightings.

  \begin{table*}[htbp]
  \centering
  \caption{Longitudinal Trajectory (2019--2026) by provider group: Stage~1 pooled mean star rating ($\bar{S}^{\text{pool}}_{g,t}$, stars), Stage~3 provider-normalized substantive $1\text{--}2\star$ share (\%), and Stage~3 superficial $5\star$ share ($F_{g,t}$, \%). No Google reviews are available for November 2023--June 2024.}
  \label{tab:longitudinal_trends}
  \small
  \setlength{\tabcolsep}{5pt}
  \renewcommand{\arraystretch}{1.15}
  \begin{adjustbox}{max width=\textwidth}
  \begin{tabular}{@{} l ccc ccc ccc ccc @{}}
  \toprule
  & \multicolumn{3}{c}{\textbf{Harel}} & \multicolumn{3}{c}{\textbf{The Phoenix}} & \multicolumn{3}{c}{\textbf{Clal}} & \multicolumn{3}{c}{\textbf{Comparison} ($\mathcal{P}_0$)} \\
  \cmidrule(lr){2-4} \cmidrule(lr){5-7} \cmidrule(lr){8-10} \cmidrule(l){11-13}
  \textbf{Year} & $\bar{S}^{\text{pool}}$ & Sub.\ $1\text{--}2\star$ & Sup.\ $5\star$
                & $\bar{S}^{\text{pool}}$ & Sub.\ $1\text{--}2\star$ & Sup.\ $5\star$
                & $\bar{S}^{\text{pool}}$ & Sub.\ $1\text{--}2\star$ & Sup.\ $5\star$
                & $\bar{S}^{\text{pool}}$ & Sub.\ $1\text{--}2\star$ & Sup.\ $5\star$ \\
  \midrule
  2019            & 4.30 & 32.4 & 63.2 & 4.29 & 31.1 & 60.6 & 4.22 & 33.6 & 60.7 & 4.44 & 26.6 & 65.7 \\
  2020            & 4.38 & 29.0 & 66.0 & 4.45 & 29.1 & 68.1 & 4.36 & 31.8 & 65.7 & 4.53 & 21.9 & 71.1 \\
  2021            & 4.39 & 28.2 & 65.8 & 4.43 & 25.7 & 67.0 & 4.38 & 29.9 & 66.0 & 4.54 & 22.3 & 72.0 \\
  2022            & 4.43 & 27.4 & 65.3 & 4.45 & 24.5 & 66.0 & 4.35 & 31.9 & 64.0 & 4.57 & 20.9 & 66.7 \\
  2023            & 4.40 & 31.9 & 62.9 & 4.52 & 27.3 & 67.5 & 4.39 & 33.9 & 63.4 & 4.60 & 20.3 & 65.6 \\
  2024$^{\dagger}$ & 4.35 & 43.7 & 61.9 & 4.53 & 33.8 & 70.2 & 4.27 & 46.9 & 62.1 & 4.66 & 24.8 & 57.7 \\
  2025            & 4.45 & 32.5 & 62.4 & 4.45 & 31.0 & 62.9 & 4.41 & 39.4 & 62.5 & 4.67 & 21.2 & 64.5 \\
  2026            & 4.60 & 27.9 & 66.9 & 4.61 & 27.9 & 67.5 & 4.53 & 31.2 & 64.6 & 4.70 & 25.8 & 66.5 \\
  \bottomrule
  \multicolumn{13}{@{}l}{\footnotesize $^{\dagger}$July--December 2024 only. $\bar{S}^{\text{pool}}$ in stars; Sub.\ $1\text{--}2\star$ and Sup.\ $5\star$ in percent.}
  \end{tabular}
  \end{adjustbox}
  \end{table*}

Over the longitudinal horizon (Figure~\ref{fig:overall_temporal}(c) and Table~\ref{tab:longitudinal_trends}), $1/N$ provider-normalized ratings across the three insurer networks remained between $4.25\star$ and $4.51\star$ from 2019 through 2023. In the second half of 2024, after Google reviews resumed, provider-normalized mean ratings fell to $3.78\star$ in Harel, $4.04\star$ in The Phoenix, and $3.61\star$ in Clal, whereas the comparison group remained at $4.41\star$. Because pooled 2024 ratings declined far less ($4.27\star\text{--}4.53\star$), this drop was concentrated among providers with few reviews in that half-year. Ratings then recovered in all three contracted networks, reaching $4.35\star$ (Harel), $4.45\star$ (The Phoenix), and $4.25\star$ (Clal) on a $1/N$ basis in 2026, and $4.53\star\text{--}4.61\star$ on a pooled basis ($4.59\star$ combined across contracted networks). Pooled comparison-group ratings also rose over the period, from $4.44\star$ in 2019 to $4.70\star$ in 2026, so the upward drift in headline ratings is market-wide.

\begin{figure*}[htbp]
    \centering
    \includegraphics[width=\textwidth]{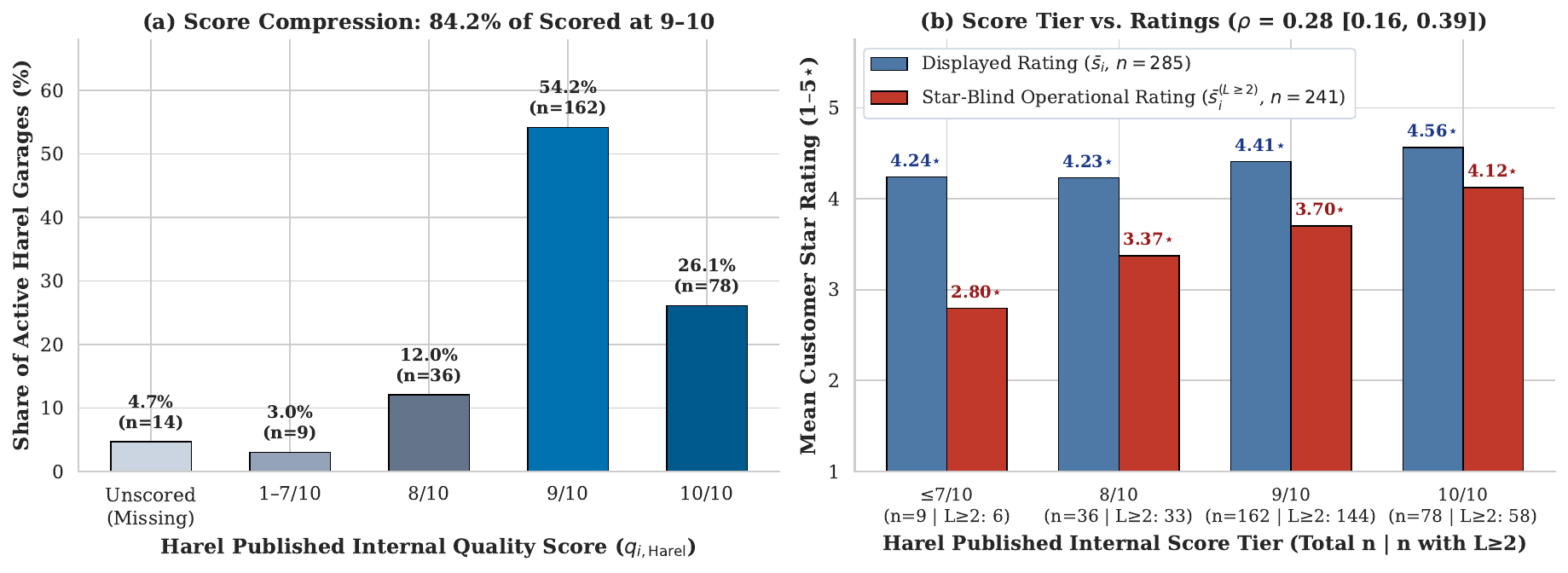}
    \caption{Insurer-Published Internal Scores ($q_{i,\text{Harel}}$) vs.\ Customer Ratings: (a)~Distribution of published internal scores across active Harel garages ($N = 299$); and (b)~Mean displayed star rating ($\bar{s}_i$) and Stage~4 star-blind operational rating ($\bar{s}^{(L\ge 2)}_i$) by internal score tier, with the Spearman correlation between score and operational rating among scored garages (95\% bootstrap CI).}
    \label{fig:harel_internal}
\end{figure*}

\subsection{Comparison of Company-Published Internal\\ Scores and Review Ratings}

We next examine the relationship between the insurer-published internal quality scores $q_{i,\text{Harel}} \in [1, 10]$ in $\mathcal{D}_{\text{comp}}$ and customer review metrics across the $299$ active Harel-contracted facilities ($285$ of which have a published score). Figure~\ref{fig:harel_internal} and Table~\ref{tab:harel_internal} summarize the distribution of internal scores and the corresponding customer ratings.

As shown in Figure~\ref{fig:harel_internal}(a) and Table~\ref{tab:harel_internal}, $54.2\%$ ($n = 162$) of active contracted facilities carry an internal score of $9/10$ and $26.1\%$ ($n = 78$) carry a score of $10/10$, totaling $80.3\%$ of all active garages ($84.2\%$ of the $285$ scored garages). Another $12.0\%$ ($n = 36$) receive a score of $8/10$, while only $3.0\%$ ($n = 9$) receive a score of $7/10$ or lower. Because $q_{i,\text{Harel}}$ is a discrete, ceiling-compressed ordinal score, we report Spearman rank correlations ($\rho$) as the primary measure and Pearson correlations ($r$) as a secondary one, both among scored facilities with $95\%$ bootstrap confidence intervals (unscored facilities are missing data, not scores of zero). The score correlates weakly but positively with Stage~3 substantive review ratings ($\rho = 0.20$ $[0.09, 0.31]$; $r = 0.17$ $[0.06, 0.28]$), with Stage~4 star-blind operational ratings ($\rho = 0.28$ $[0.16, 0.39]$; $r = 0.30$ $[0.18, 0.39]$), and with raw ratings ($\rho = 0.27$ $[0.16, 0.38]$), and negatively with substantive $1\text{--}2\star$ complaint shares ($\rho = -0.22$ $[-0.33, -0.10]$). Operational ratings decline monotonically across score tiers, from $4.12\star$ at $10/10$ to $3.70\star$ at $9/10$, $3.37\star$ at $8/10$, and $2.80\star$ at $7/10$ or lower (Figure~\ref{fig:harel_internal}(b)). The score thus carries some information, but its compression means that $80\%$ of the network shares the top two categories, within which the mean substantive $1\text{--}2\star$ complaint shares are $27.1\%$ ($9/10$) and $22.0\%$ ($10/10$).

\begin{table*}[htbp]
\centering
\caption{Harel Published Internal Quality Scores ($1\text{--}10$)
vs.\ Customer Star Ratings and Low-Rating Shares
($N = 299$ Active Garages).}
\label{tab:harel_internal}
\small
\setlength{\tabcolsep}{4pt}
\renewcommand{\arraystretch}{1.15}

\begin{adjustbox}{max width=\textwidth}
\begin{tabular}{@{}lcccccc@{}}
\toprule
\textbf{Published Internal} &
\textbf{Garages} &
\textbf{Network} &
\textbf{Raw Rating} &
\textbf{Operational Rating} &
\textbf{Goodhart Gap} &
\textbf{Substantive} \\
\textbf{Score} ($q_{i,\text{Harel}}$) &
($n$) &
\textbf{Share} &
($\bar{s}_i$) &
($\bar{s}^{(L\ge 2)}_i$) &
($\mathrm{GDI}_i$) &
\textbf{$1\text{--}2\star$ Share} \\
\midrule

Score $10 / 10$ & 78 & 26.1\% &
$4.56\star$ & $4.12\star$ & $+0.50\star$ & 22.0\% \\

Score $9 / 10$ & 162 & 54.2\% &
$4.41\star$ &  $3.70\star$ & $+0.68\star$ & 27.1\% \\

Score $8 / 10$ & 36 & 12.0\% &
$4.23\star$ & $3.37\star$ & $+0.85\star$ & 32.6\% \\

Score $\le 7 / 10$ (Scores 1--7) & 9 & 3.0\% &
$4.24\star$ & $2.80\star$ & $+1.41\star$ & 41.9\% \\

Unscored (no published score) & 14 & 4.7\% &
$4.57\star$ & $4.09\star$ & $+0.48\star$ & 16.2\% \\

\midrule
\textbf{All Active Harel Garages} &
\textbf{299} &
\textbf{100.0\%} &
$\boldsymbol{4.43\star}$ &
$\boldsymbol{3.75\star}$ &
$\boldsymbol{+0.67\star}$ &
\textbf{26.4\%} \\
\bottomrule
\multicolumn{7}{@{}l}{\footnotesize Operational rating and GDI use garages with at least three $L \ge 2$ reviews ($n = 58, 144, 33, 6, 12$; total $253$).} \\
\end{tabular}
\end{adjustbox}
\end{table*}

\subsection{Stage 3: Superficial Five-Star Filtering, Campaign Detection, and Spatial Distribution}

Stage~3 removes superficial five-star reviews ($f_{i,j} = 1$) to evaluate substantive operational reviews ($z_{i,j} = 1$) and identifies providers meeting the solicitation campaign criteria ($C_i = 1$). Across the full dataset, superficial five-star evaluations account for $63.3\%\text{--}67.1\%$ of all reviews within the four provider groups, while low-specificity five-star reviews ($L \in \{0, 1\}$) represent $71.1\%$ of unique reviews. In the 2026 audit window, $63$ of the $313$ eligible providers ($20.1\%$) satisfy the campaign anomaly condition ($n_{i,t^*} \ge 10$ and superficial five-star share $\ge 0.75$).

\begin{figure*}[htbp]
    \centering
    \includegraphics[width=\textwidth]{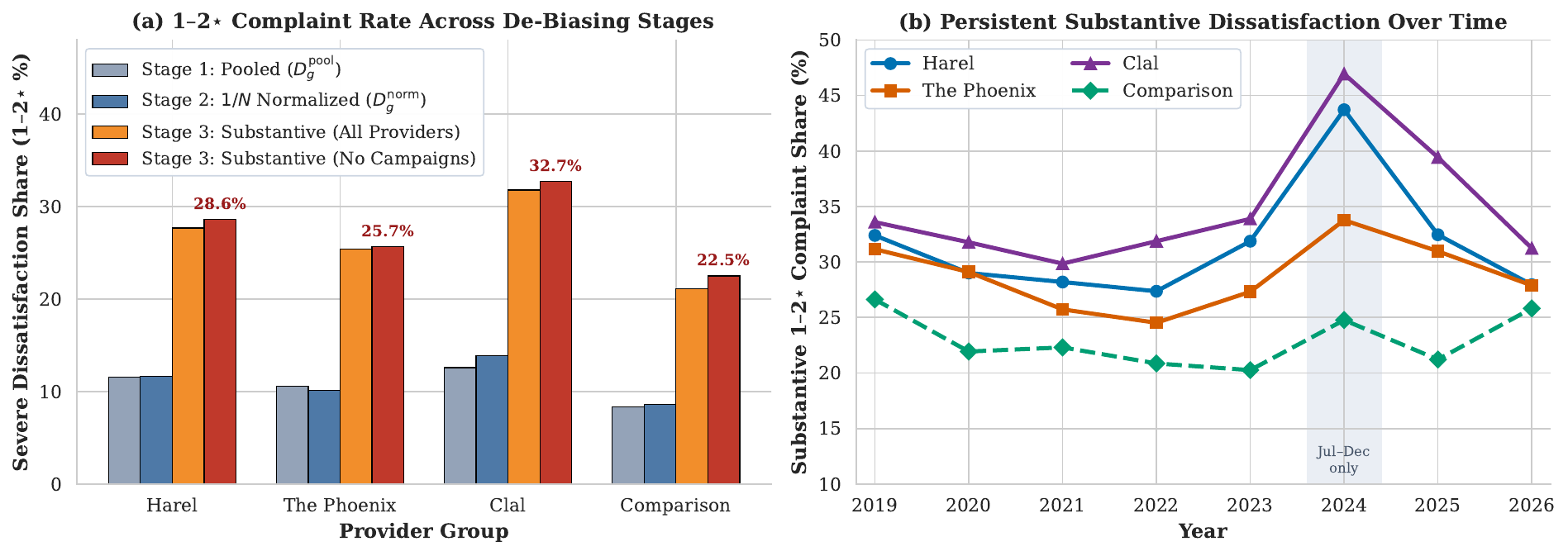}
    \caption{Stage~3 Substantive Filtering and Campaign Exclusion: (a)~Comparison of $1\text{--}2\star$ low-rating shares across Stage~1 (pooled), Stage~2 ($1/N$ normalized), Stage~3 (substantive reviews, all providers $\mathcal{P}_g$), and Stage~3 excluding the $63$ campaign-flagged providers ($\mathcal{P}^{(-C)}_g$, $\gamma = 0.75$); and (b)~Annual trajectory of Stage~3 provider-normalized substantive $1\text{--}2\star$ shares from 2019 to 2026 (2024: July--December only).}
    \label{fig:stage3_campaigns}
\end{figure*}

Figure~\ref{fig:stage3_campaigns}(a) and Table~\ref{tab:four_stage_network} (Panels~A and~B) compare network metrics before and after Stage~3 filtering:
\begin{itemize}
    \item \textbf{Substantive Review Ratings ($\mathcal{P}_g$):} Restricting the calculation to substantive operational reviews ($z_{i,j} = 1$) reduces the $1/N$ provider mean rating from $4.42\star$ to $3.84\star$ in Harel, from $4.49\star$ to $3.94\star$ in The Phoenix, from $4.32\star$ to $3.66\star$ in Clal, and from $4.55\star$ to $4.10\star$ in the out-of-network comparison group. Concurrently, the $1\text{--}2\star$ low-rating share increases from $11.6\%$ to $27.7\%$ in Harel, from $10.2\%$ to $25.4\%$ in The Phoenix, from $13.9\%$ to $31.8\%$ in Clal, and from $8.6\%$ to $21.1\%$ in $\mathcal{P}_0$. Because the superficial filter removes only five-star reviews, part of this increase is mechanical; the informative quantity is the size of the increase relative to the comparison group.
    \item \textbf{Exclusion of Campaign-Flagged Providers ($\mathcal{P}^{(-C)}_g$):} Among the $63$ campaign-flagged facilities ($C_i = 1$), the mean displayed rating is $4.66\star$ with a raw $1\text{--}2\star$ share of $6.3\%$, whereas their substantive $1\text{--}2\star$ share is $18.6\%$. Excluding these facilities ($\mathcal{P}^{(-C)}_g$, Table~\ref{tab:four_stage_network}, Panel~B) lowers the Stage~3 substantive mean rating to $3.80\star$ in Harel, $3.93\star$ in The Phoenix, and $3.62\star$ in Clal (and to $4.04\star$ in $\mathcal{P}_0$), while raising the substantive $1\text{--}2\star$ share to $28.6\%$ (Harel), $25.7\%$ (The Phoenix), and $32.7\%$ (Clal), compared with $22.5\%$ in $\mathcal{P}_0$. The direction of these changes is the same under more permissive thresholds ($\gamma = 0.65$: $29.4\%$, $26.1\%$, $33.6\%$; $\gamma = 0.55$: $30.3\%$, $27.3\%$, $34.5\%$).
    \item \textbf{Longitudinal Substantive Trajectory (2019--2026):} As shown in Figure~\ref{fig:stage3_campaigns}(b) and Table~\ref{tab:longitudinal_trends}, the provider-normalized substantive $1\text{--}2\star$ share peaked in the second half of 2024 at $43.7\%$ in Harel and $46.9\%$ in Clal ($33.8\%$ in The Phoenix and $24.8\%$ in $\mathcal{P}_0$). In 2025--2026 the substantive $1\text{--}2\star$ share declined but remained at $27.9\%\text{--}32.5\%$ in Harel, $27.9\%\text{--}31.0\%$ in The Phoenix, and $31.2\%\text{--}39.4\%$ in Clal ($20.4\%\text{--}28.9\%$ on a pooled substantive basis), above the comparison group in every year on both bases. In 2026, contracted-network reviews averaged $4.59\star$ on a pooled basis, while $21.8\%$ of their substantive reviews ($z_{i,j}=1$) carried one or two stars.
\end{itemize}

\begin{figure*}[htbp]
    \centering
    \includegraphics[width=\textwidth]{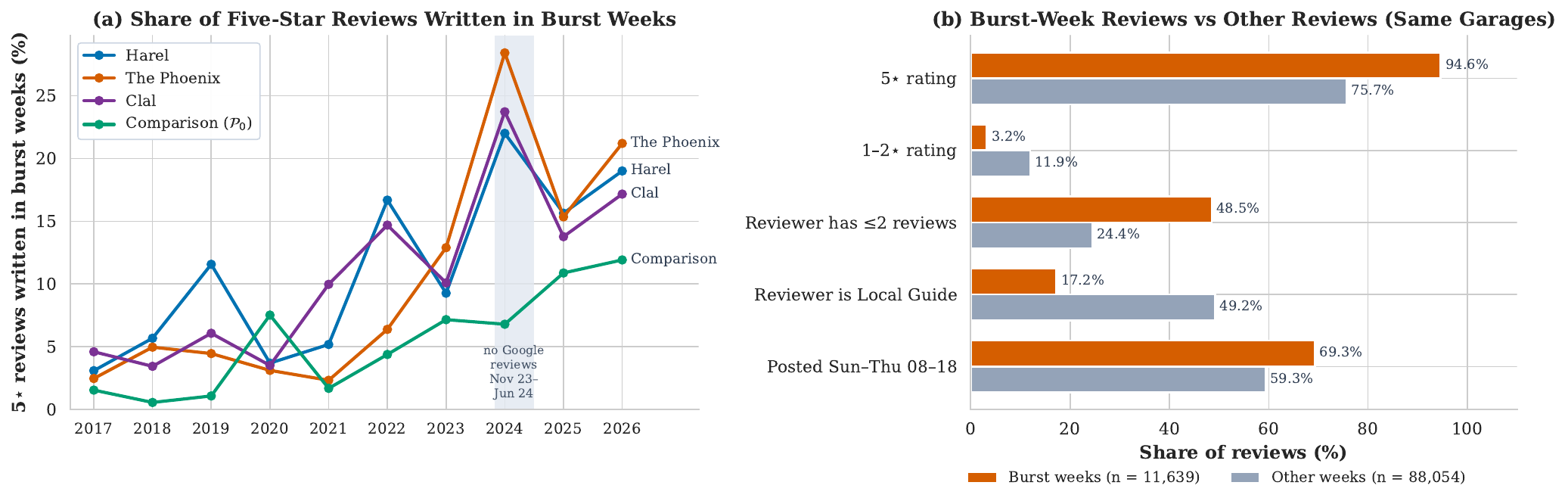}
    \caption{Statistical Burst Evidence for Five-Star Solicitation Campaigns: (a)~Share of each year's five-star reviews written in burst weeks (weeks with an improbable surge in a provider's review volume, Poisson $p < 10^{-3}$) by provider group; the shaded band marks the period without Google reviews (November 2023--June 2024). (b)~Characteristics of burst-week reviews versus all other reviews of the same providers.}
    \label{fig:bursts}
\end{figure*}

\paragraph{Statistical burst evidence.} The burst test identifies $878$ burst weeks at $241$ providers, containing $11{,}639$ reviews ($8.6\%$ of the corpus). Reviews written in burst weeks differ sharply from other reviews of the same providers (Figure~\ref{fig:bursts}(b)): $94.6\%$ are five-star (vs.\ $75.7\%$), $3.2\%$ are one- or two-star (vs.\ $11.9\%$), $48.5\%$ come from reviewers with at most two Google reviews in total (vs.\ $24.4\%$), only $17.2\%$ come from Local Guides (vs.\ $49.2\%$), and $69.3\%$ are posted Sunday--Thursday between 08:00 and 18:00 (vs.\ $59.3\%$; all differences have bootstrap CIs excluding zero). Of all burst weeks, $75.4\%$ consist of at least $90\%$ five-star reviews, whereas only $1.7\%$ are predominantly one- or two-star. This combination of a sudden volume surge of almost exclusively five-star reviews from reviewers with few Google reviews, posted during business hours, is the signature predicted by on-site solicitation and is inconsistent with organic surges, which would carry mixed ratings and ordinary reviewers. The signature strengthens under stricter burst definitions (with $n_{i,w} \ge 10$ and $p < 10^{-5}$: $97.1\%$ five-star; $90.7\%$ of burst weeks at least $90\%$ five-star).

Burst campaigns occurred at $45.5\%$ of active Harel garages, $41.7\%$ of The Phoenix, and $46.1\%$ of Clal, compared with $24.1\%$ of comparison garages ($29.8\%$, $28.7\%$, $28.7\%$, and $12.8\%$, respectively, since 2025), and they account for $10$--$12\%$ of all five-star reviews in the networks versus $6.4\%$ in $\mathcal{P}_0$.

The share of five-star reviews written in burst weeks rose from about $4\%$ in 2017--2018 to $15.0\%$ in 2025 and $16.6\%$ in 2026 (Figure~\ref{fig:bursts}(a)). The share was higher still in the second half of 2024, but this peak likely reflects the resumption of Google reviews after the November 2023--June 2024 gap: because the expected weekly rate is estimated from weeks before the gap, a backlog of reviews posted after resumption can register as a burst.  Because larger providers offer more statistical power to detect bursts, we adjust for organic (non-burst) review volume: contracted garages remain $1.5$ times as likely to show a burst (odds ratio $1.48$, 95\% CI $[0.78, 2.81]$; $1.71$ $[0.86, 3.42]$ for bursts since 2025), a consistent but not statistically conclusive difference. The two campaign measures point to the same providers: $37$ of the $63$ providers flagged by $C_i$ ($58.7\%$) also show a burst since 2025, compared with $113$ of the $549$ unflagged providers ($20.6\%$). Excluding providers with bursts since 2025 raises the substantive $1\text{--}2\star$ share in all three networks (Harel $27.7\% \to 29.1\%$, The Phoenix $25.4\% \to 27.2\%$, Clal $31.8\% \to 33.0\%$) but not in the comparison group ($21.1\% \to 20.7\%$), indicating that campaigns mask detailed complaints mainly inside the networks. The direct effect of burst reviews on a provider's displayed rating is modest on average ($+0.04\star$; $+0.12\star$ or more for the top decile of affected providers), but burst reviews are less often detailed ($6.6\%$ vs.\ $10.1\%$ with $L \ge 2$), diluting the substantive accounts that consumers could otherwise find.

\begin{figure*}[htbp]
    \centering
    \includegraphics[width=\textwidth]{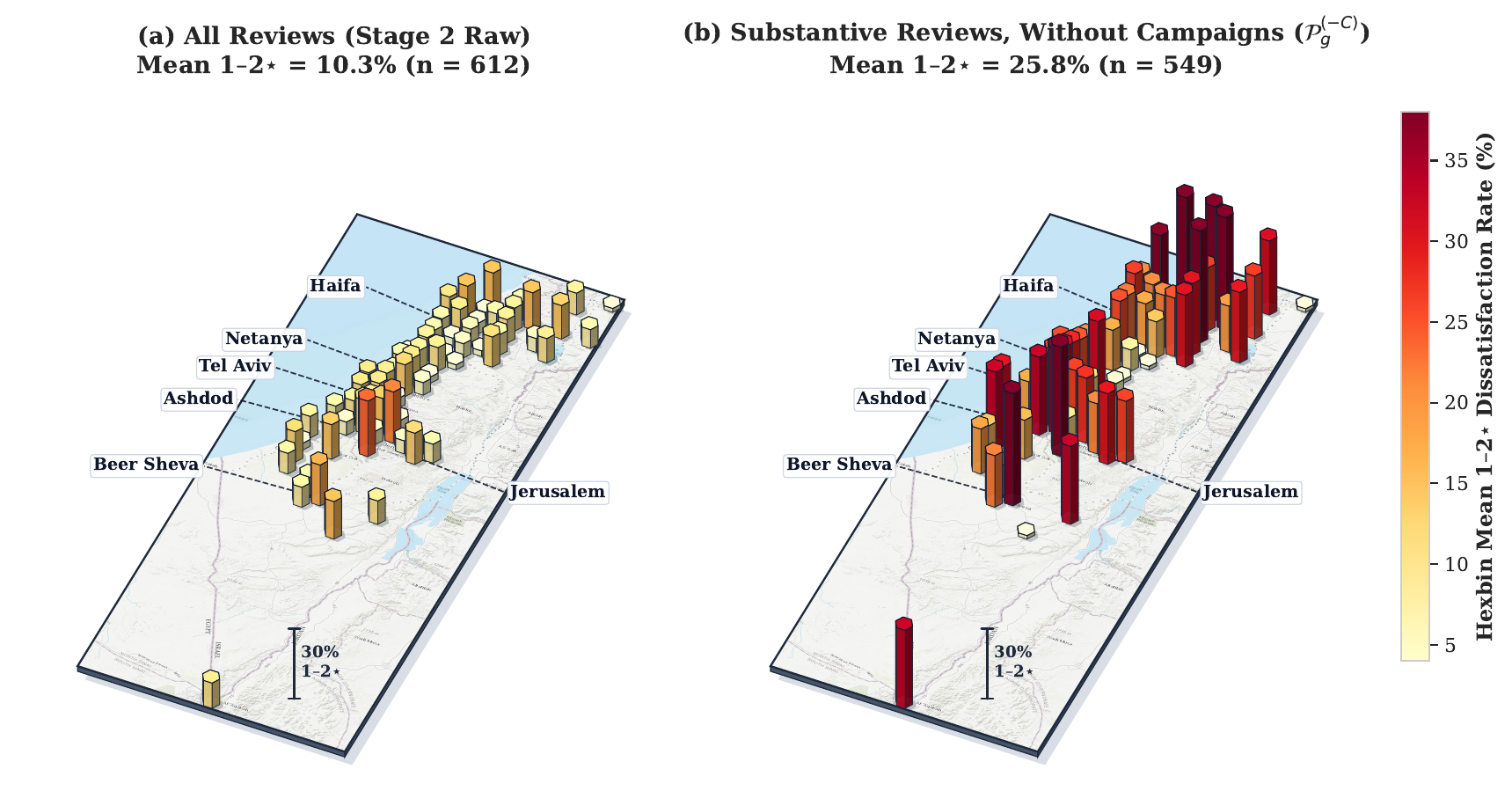}
    \caption{Three-Dimensional Hexagonal Spatial Map of Active Providers Across Israel: (a)~Stage~2 raw $1\text{--}2\star$ share across all active garages ($\text{mean} = 10.3\%$, $n = 612$); and (b)~Stage~3 substantive $1\text{--}2\star$ share excluding the $63$ campaign-flagged garages ($\mathcal{P}^{(-C)}_g$, $\gamma = 0.75$, $\text{mean} = 25.8\%$, $n =
  549$). Hexagon prism height and color denote the mean $1\text{--}2\star$ share in each geographic cell.}
    \label{fig:3d_spatial_map}
\end{figure*}

Figure~\ref{fig:3d_spatial_map} presents the geographic distribution of provider-level $1\text{--}2\star$ shares across Israel using three-dimensional hexagonal columns plotted on the regional map. Under Stage~2 raw ratings (Figure~\ref{fig:3d_spatial_map}(a)), provider-level low-rating shares average $10.3\%$ nationwide.  Under Stage~3, restricting to substantive reviews raises the mean $1\text{--}2\star$ share to $25.0\%$ across all active facilities ($\mathcal{P}_g$), and to $25.8\%$ once the $63$ campaign-flagged facilities are excluded ($\mathcal{P}^{(-C)}_g$, Figure~\ref{fig:3d_spatial_map}(b)).
The elevated substantive complaint shares are not confined to a single region: the mean substantive $1\text{--}2\star$ share is $26.0\%$ in the Center, $24.4\%$ in the North, and $22.2\%$ in the South, indicating a nationwide rather than a regional pattern.

\begin{table*}[htbp]
\centering
\caption{Summary of Metrics Across All Four Stages by Insurance Network, Campaign Exclusion, and Multi-Homing Degree. Panel~B excludes the $63$ providers flagged by $C_i$ ($\gamma = 0.75$).
Stages~1--3 use all $688$ providers with reviews; Stage~4 uses active providers ($\ge 10$ reviews) with at least three $L \ge 2$ reviews.}
\label{tab:four_stage_network}
\small
\begin{adjustbox}{max width=\textwidth}
\begin{tabular}{@{} l cc cc cc cc @{}}
\toprule
& \multicolumn{2}{c}{\textbf{Stage 1: Pooled}} & \multicolumn{2}{c}{\textbf{Stage 2: $1/N$ Norm.}} & \multicolumn{2}{c}{\textbf{Stage 3: Substantive}} & \multicolumn{2}{c}{\textbf{Stage 4: Star-Blind}} \\
\cmidrule(lr){2-3} \cmidrule(lr){4-5} \cmidrule(lr){6-7} \cmidrule(l){8-9}
\textbf{Provider Group ($g$)} & $\bar{S}^{\text{pool}}_{g}$ & $D^{\text{pool}}_{g}$ & $\bar{S}^{\text{norm}}_{g}$ & $D^{\text{norm}}_{g}$ & \textbf{Sub.\ $\star$} & \textbf{Sub.\ $1\text{--}2\star$} & $\bar{s}^{(L\ge 2)}_g$ & $\textbf{GDI}_g$ \\
\midrule
\multicolumn{9}{@{}l}{\emph{Panel A: Full Network Rosters (All Reviewed Providers, $\mathcal{P}_g$)}} \\
Harel Network & $4.41\star$ & 11.5\% & $4.42\star$ & 11.6\% & $3.84\star$ & 27.7\% & $3.75\star$ & $+0.67\star$ \\
The Phoenix Network & $4.44\star$ & 10.6\% & $4.49\star$ & 10.2\% & $3.94\star$ & 25.4\% & $3.83\star$ & $+0.67\star$ \\
Clal Insurance Network & $4.35\star$ & 12.6\% & $4.32\star$ & 13.9\% & $3.66\star$ & 31.8\% & $3.51\star$ & $+0.83\star$ \\
Out-of-Network Comparison ($\mathcal{P}_0$) & $4.56\star$ & 8.3\% & $4.55\star$ & 8.6\% & $4.10\star$ & 21.1\% & $3.96\star$ & $+0.57\star$ \\
\midrule
\multicolumn{9}{@{}l}{\emph{Panel B: Campaign-Excluded Rosters ($\mathcal{P}^{(-C)}_g$, Excluding Flagged Solicitation Garages)}} \\
Harel Network ($\mathcal{P}^{(-C)}_{\text{Harel}}$) & $4.35\star$ & 12.6\% & $4.40\star$ & 12.2\% & $3.80\star$ & 28.6\% & $3.72\star$ & $+0.67\star$ \\
The Phoenix Network ($\mathcal{P}^{(-C)}_{\text{Phoenix}}$) & $4.41\star$ & 11.2\% & $4.47\star$ & 10.6\% & $3.93\star$ & 25.7\% & $3.84\star$ & $+0.64\star$ \\
Clal Network ($\mathcal{P}^{(-C)}_{\text{Clal}}$) & $4.32\star$ & 13.2\% & $4.30\star$ & 14.3\% & $3.62\star$ & 32.7\% & $3.48\star$ & $+0.84\star$ \\
Comparison ($\mathcal{P}^{(-C)}_{0}$) & $4.54\star$ & 8.9\% & $4.53\star$ & 9.1\% & $4.04\star$ & 22.5\% & $3.87\star$ & $+0.63\star$ \\
\midrule
\multicolumn{9}{@{}l}{\emph{Panel C: Breakdown by Provider Multi-Homing Degree ($m_i = \sum_{c \in \mathcal{C}} A_{i,c}$)}} \\
Out-of-Network ($m_i = 0$, $n=144$) & $4.56\star$ & 8.3\% & $4.55\star$ & 8.6\% & $4.10\star$ & 21.1\% & $3.96\star$ & $+0.57\star$ \\
Single-Insurer ($m_i = 1$, $n=314$) & $4.44\star$ & 10.7\% & $4.49\star$ & 10.1\% & $3.99\star$ & 23.9\% & $3.86\star$ & $+0.64\star$ \\
Dual-Insurer ($m_i = 2$, $n=167$) & $4.36\star$ & 12.6\% & $4.34\star$ & 13.5\% & $3.73\star$ & 30.1\% & $3.59\star$ & $+0.75\star$ \\
Triple-Insurer ($m_i = 3$, $n=63$) & $4.42\star$ & 11.1\% & $4.41\star$ & 11.9\% & $3.69\star$ & 31.7\% & $3.66\star$ & $+0.77\star$ \\
\bottomrule
\end{tabular}
\end{adjustbox}
\end{table*}

\subsection{Stage 4: Star-Blind Operational Ratings, Goodhart Distortion Index, and Failure Channels}

Stage~4 evaluates reviews using the star-blind process-specificity score $L(u_{i,j}) \in \{0, 1, 2, 3\}$. Across all $135{,}372$ unique reviews, $52.5\%$ ($n = 71{,}083$) are classified as $L_0$, $37.9\%$ ($n = 51{,}302$) as $L_1$, $6.1\%$ ($n = 8{,}302$) as $L_2$, and $3.5\%$ ($n = 4{,}685$) as $L_3$. Mean ratings are highest at $L_1$ and fall sharply at $L_2$--$L_3$ ($4.46\star$, $4.55\star$, $4.00\star$, and $3.31\star$ for $L_0$--$L_3$), a pattern that also holds in the comparison group ($4.54\star$, $4.70\star$, $4.35\star$, $3.66\star$). Retaining only high-specificity operational reviews ($L \ge 2$, $9.6\%$ of the corpus) yields each provider's star-blind operational rating $\bar{s}^{(L\ge 2)}_i$ and Goodhart Distortion Index $\text{GDI}_i = \bar{s}_i - \bar{s}^{(L\ge 2)}_i$.

\begin{figure*}[htbp]
    \centering
    \includegraphics[width=\textwidth]{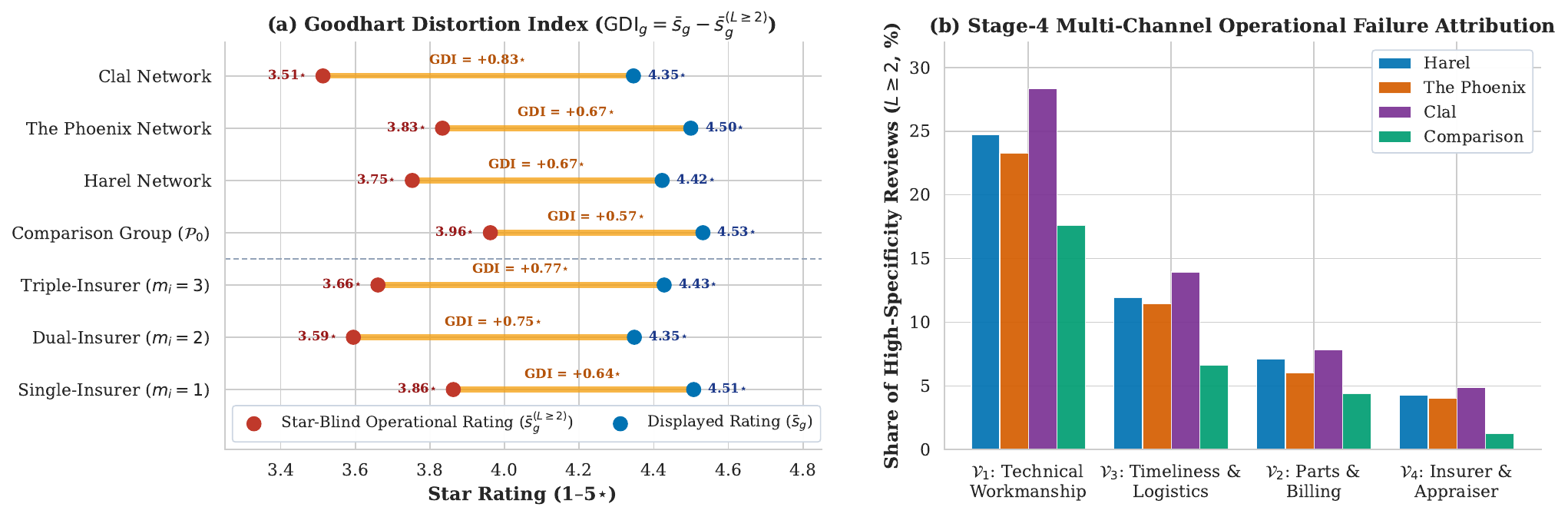}
    \caption{Stage~4 Star-Blind Semantic Decomposition: (a)~Displayed provider mean ratings ($\bar{s}_g$), star-blind operational ratings ($\bar{s}^{(L\ge 2)}_g$), and Goodhart Distortion Index ($\text{GDI}_g$) by insurance network and multi-homing degree ($m_i \in \{1, 2, 3\}$); and (b)~Incidence of operational failure channels ($\mathcal{V}_1\text{--}\mathcal{V}_4$) among high-specificity reviews ($L \ge 2$): share of all $L \ge 2$ reviews that are rated $\le 3\star$ and mention the channel. Groups are defined by network membership, so multi-homing providers appear in each of their networks.}
    \label{fig:stage4_gdi_failures}
\end{figure*}

As reported in Figure~\ref{fig:stage4_gdi_failures}(a) and Table~\ref{tab:four_stage_network} (Panel~A), the mean star-blind operational rating $\bar{s}^{(L\ge 2)}_g$ is $3.75\star$ in Harel, $3.83\star$ in The Phoenix, and $3.51\star$ in Clal, compared with $3.96\star$ in the out-of-network comparison group $\mathcal{P}_0$. The resulting mean Goodhart Distortion Index $\text{GDI}_g$ equals $+0.67\star$ in Harel (95\% CI $[0.59, 0.75]$), $+0.67\star$ in The Phoenix ($[0.57, 0.76]$), and $+0.83\star$ in Clal ($[0.74, 0.93]$), compared with $+0.57\star$ in $\mathcal{P}_0$ ($[0.41, 0.74]$). Relative to the comparison group, the difference is $+0.10\star$ for Harel ($[-0.08, 0.28]$), $+0.10\star$ for The Phoenix ($[-0.10, 0.28]$), and $+0.26\star$ for Clal ($[0.07, 0.45]$).

Because $72\text{--}78\%$ of contracted network facilities are dedicated collision bodyshops whereas $95\%$ of the comparison group ($\mathcal{P}_0$) are general non-bodyshop garages, comparing the full rosters mixes insurer affiliation with facility type.  Dedicated bodyshops exhibit smaller rating gaps than other garages (mean $\text{GDI}$ $+0.55\star$ vs.\ $+0.86\star$), so the unadjusted network-versus-$\mathcal{P}_0$ differences above understate the difference among comparable garages. To make a direct like-for-like comparison, we evaluate non-bodyshop garages separately across all groups. Among non-bodyshop garages, the mean $\text{GDI}$ is $+1.05\star$ in Harel, $+0.98\star$ in The Phoenix, and $+1.16\star$ in Clal, compared with only $+0.58\star$ in the comparison group $\mathcal{P}_0$, representing statistically significant differences of $+0.47\star$ ($95\%$ CI $[0.25, 0.69]$), $+0.41\star$ ($[0.17, 0.64]$), and $+0.59\star$ ($[0.35, 0.81]$), respectively.

When providers are grouped by multi-homing degree $m_i$ (Table~\ref{tab:four_stage_network}, Panel~C, and Figure~\ref{fig:stage4_gdi_failures}(a)), single-network providers ($m_i = 1$) record a mean displayed rating of $4.51\star$, a star-blind operational rating of $3.86\star$, and a Goodhart Distortion Index of $+0.64\star$. Dual-network providers ($m_i = 2$) record a displayed rating of $4.35\star$, an operational rating of $3.59\star$, and $\text{GDI} = +0.75\star$ (Stage~3 substantive $1\text{--}2\star$ share $30.1\%$), and triple-network providers ($m_i = 3$) record $4.43\star$, $3.66\star$, and $\text{GDI} = +0.77\star$ (substantive $1\text{--}2\star$ share $31.7\%$). The gradient also holds within contracted bodyshops alone, where no external comparison group is required: bodyshops serving two or three insurers ($n = 168$) have lower operational ratings than single-insurer bodyshops 
($n = 187$; operational ratings and gaps use the $143$ multi-insurer and $150$ single-insurer bodyshops with at least three specific reviews; $3.75\star$ vs.\ $4.17\star$, difference $-0.43\star$ $[-0.63, -0.22]$), higher substantive $1\text{--}2\star$ shares ($27.7\%$ vs.\ $17.6\%$, $+10.1$ points $[5.2, 15.0]$), and larger gaps ($+0.67\star$ vs.\ $+0.43\star$, $+0.24\star$ $[0.08, 0.38]$).

\begin{table*}[htbp]
\centering
\caption{Stage-4 Multi-Channel Failure Attribution Within
High-Specificity Operational Reviews ($L \ge 2$): Share of $L \ge 2$ Reviews Rated $\le 3\star$ That Mention Each Channel (Groups by Network Membership).}
\label{tab:failure_taxonomy}
\small
\setlength{\tabcolsep}{4pt}
\renewcommand{\arraystretch}{1.2}

\begin{adjustbox}{max width=\textwidth}
\begin{tabular}{@{}lccccc@{}}
\toprule
\makecell[l]{\textbf{Provider}\\\textbf{Sample}} &
\makecell{\textbf{Specific Reviews}\\
$|\mathcal{R}^{(L\ge 2)}|$} &
\makecell{\textbf{$\mathcal{V}_1$: Technical}\\
\textbf{Workmanship}} &
\makecell{\textbf{$\mathcal{V}_3$: Timeliness}\\
\textbf{\& Logistics}} &
\makecell{\textbf{$\mathcal{V}_2$: Parts \&}\\
\textbf{Billing Integrity}} &
\makecell{\textbf{$\mathcal{V}_4$: Insurer \&}\\
\textbf{Appraiser Friction}} \\
\midrule

Harel Network &
7,670 & 24.7\% & 12.0\% & 7.1\% & 4.3\% \\

The Phoenix Network &
4,908 & 23.3\% & 11.5\% & 6.0\% & 4.0\% \\

Clal Insurance Network &
6,210 & 28.3\% & 13.9\% & 7.8\% & 4.9\% \\

\midrule

\makecell[l]{Out-of-Network\\Comparison ($\mathcal{P}_0$)} &
1,818 & 17.6\% & 6.7\% & 4.4\% & 1.3\% \\

\bottomrule
\end{tabular}
\end{adjustbox}
\end{table*}

Lastly, Figure~\ref{fig:stage4_gdi_failures}(b) and Table~\ref{tab:failure_taxonomy} report the frequency of the four operational failure channels ($\phi^{(1)}_{i,j}\text{--}\phi^{(4)}_{i,j}$) within high-specificity evaluations ($L \ge 2$). Technical Workmanship ($\mathcal{V}_1$) is the most frequent failure channel across all four groups, appearing in $24.7\%$ of high-specificity reviews in Harel, $23.3\%$ in The Phoenix, $28.3\%$ in Clal, and $17.6\%$ in the comparison group $\mathcal{P}_0$. Timeliness and Service Logistics failures ($\mathcal{V}_3$) occur in $12.0\%$ (Harel), $11.5\%$ (The Phoenix), and $13.9\%$ (Clal) of high-specificity reviews, compared with $6.7\%$ in $\mathcal{P}_0$. Parts and Billing Integrity disputes ($\mathcal{V}_2$) appear in $7.1\%$ (Harel), $6.0\%$ (The Phoenix), and $7.8\%$ (Clal) versus $4.4\%$ in $\mathcal{P}_0$. Insurer and Appraiser Friction ($\mathcal{V}_4$) appears in $4.3\%$ (Harel), $4.0\%$ (The Phoenix), and $4.9\%$ (Clal) of high-specificity reviews, compared with $1.3\%$ in $\mathcal{P}_0$. These shares partly reflect the overall negativity of detailed reviews in each group: $33.2\%$, $30.2\%$, and $37.8\%$ of high-specificity reviews in the three networks are rated $\le 3\star$, versus $22.1\%$ in $\mathcal{P}_0$.

\subsection{Metadata-Blinded Human and LLM Validation Results}

We compare the automated Stage~4 classifier ($L_0\text{--}L_3$) with two independent blind human annotators and the zero-shot Gemini~4 Hydrogen judge on the $N = 120$ stratified, metadata-stripped benchmark reviews.
On the primary binary task ($L \ge 2$ vs.\ $L \le 1$), the automated classifier agrees with the two human annotators on $85.0\%$ and $87.5\%$ of reviews (Cohen's $\kappa = 0.700$ and $0.750$) and with the LLM judge on $84.2\%$ ($\kappa = 0.683$). This is comparable to the agreement between the two human annotators themselves ($85.8\%$, $\kappa = 0.722$; Fleiss' $\kappa = 0.721$ across the three independent annotators). On the four ordinal tiers, quadratic-weighted agreement ranges from $\kappa_w = 0.820$ to $0.847$. Re-weighted to the corpus tier distribution, the automated $L \ge 2$ label has a precision of $74$--$94\%$ and a recall of $37$--$53\%$ against the two human annotators. The classifier is therefore conservative: it misses some substantive reviews, but the reviews it labels as substantive are usually judged substantive by the annotators. Full confusion matrices and pairwise metrics are reported in Table~\ref{tab:blind_validation}.

\section{Discussion}
\label{sec:disscussion}
From our study's results, several key insights emerge in the order of our auditing stages. First, the Stage~1 and Stage~2 findings (Figure~\ref{fig:overall_temporal} and Table~\ref{tab:longitudinal_trends}) explain why standard online star averages fail to alert consumers to widespread service problems. Consistent with prior evidence on the extreme J-shaped polarity of online ratings \cite{schoenmueller2020polarity,hu2009overcoming}, raw platform evaluations in our corpus are heavily skewed toward five stars ($74.5\%\text{--}82.3\%$; Figure~\ref{fig:overall_temporal}(a)), allowing a large volume of brief five-star ratings to outweigh detailed negative complaints mathematically. Even when we give every garage equal weight under Stage~2 ($1/N$ provider normalization; Figure~\ref{fig:overall_temporal}(b) and Table~\ref{tab:four_stage_network}, Panel~A) so that high-volume facilities cannot dominate the network average, a textless five-star click inside a garage still carries the same weight as a detailed complaint about a faulty brake or chassis repair. The temporal pattern illustrates how this can play out. After Google reviews resumed in mid-2024, provider-normalized ratings in the contracted networks were sharply lower than before the war, while the comparison group was largely unaffected (Figure~\ref{fig:overall_temporal}(c) and Table~\ref{tab:longitudinal_trends}). Headline ratings then recovered in 2025--2026, a period in which burst-week reviews accounted for $15$--$17\%$ of five-star reviews (Figure~\ref{fig:bursts}(a)), while substantive $1\text{--}2\star$ shares in the networks remained above those of the comparison group. This sequence is consistent with recovery driven partly by solicited five-star ratings rather than by resolved repair problems, although our data cannot exclude genuine operational recovery.

Second, our audit of insurer-published ratings
(Figure~\ref{fig:harel_internal} and
Table~\ref{tab:harel_internal}) reveals substantial compression
at the upper end of the scale and limited correspondence with
substantive customer repair ratings. Harel's directory describes
its published ratings as reflecting customers' service experiences
\cite{harelGarageDirectory}. Nevertheless, $80.3\%$ of active
contracted garages receive scores of $9$ or $10$ out of $10$
($84.2\%$ of scored facilities;
Figure~\ref{fig:harel_internal}(a)), placing four-fifths of
the network in the top two score categories. These scores are
positively correlated with ratings in substantive
repair reviews
($\rho = 0.20\text{--}0.28$ among scored facilities;
Figure~\ref{fig:harel_internal}(b)), but only weakly: lower scores do flag garages with
worse detailed reviews, but the compression leaves the score unable to
distinguish among most of the network. Moreover, among reviews
classified as substantive, the share carrying one or two stars
exceeds $20\%$ for garages in both top score categories
(Table~\ref{tab:harel_internal}).

This divergence raises concerns about the interpretation of
summary performance indicators, consistent with the broader
literature on measurement targets and audit
\cite{strathern1997ratings,campbell1979assessing, goodhart1975problems}. Related studies show that healthcare
report cards can induce patient-selection responses
\cite{dranove2003more}, that customer demand can reward favorable
vehicle-inspection outcomes
\cite{hubbard2002experts,hubbard1998empirical}, and that
repeat-business incentives do not necessarily resolve agency
problems in auto repair \cite{schneider2012agency}. These studies
identify plausible incentive mechanisms, but they do not establish
the mechanism behind the discrepancy observed here. Differences
in sampling, response rates, evaluation timing, and the service
dimensions assessed could also contribute. Our findings therefore
show that high insurer-published service ratings can coexist
with substantial dissatisfaction in detailed repair accounts;
they do not establish that the published scores primarily reward
cost containment or administrative compliance.

Third, the Stage~3 filtering and spatial results (Figures~\ref{fig:stage3_campaigns}--\ref{fig:3d_spatial_map} and Table~\ref{tab:four_stage_network}), together with the burst analysis (Figure~\ref{fig:bursts}), show that review solicitation and ``front-desk cushioning'' shape public platform ratings \cite{askalidis2017biases,marinescu2021incentives}.
Restricting attention to substantive reviews raises severe ($1\text{--}2\star$) complaint rates across the three insurance networks from $10.2\%\text{--}13.9\%$ to $25.4\%\text{--}31.8\%$, and to $25.7\%\text{--}32.7\%$ once the $63$ campaign-flagged garages are excluded (Figure~\ref{fig:stage3_campaigns}(a) and Table~\ref{tab:four_stage_network}). The burst analysis provides evidence consistent with review solicitation: sudden waves of reviews that are $95\%$ five-star, written disproportionately by reviewers with few Google reviews in total and posted during business hours, appeared at more than $40\%$ of contracted garages. In a classic credence service like auto repair \cite{dulleck2006credence,darby1973free}, a driver picking up a freshly
washed car cannot immediately judge whether hidden mechanical work was done properly or whether the paint will peel months later. Still, the driver can immediately judge whether the receptionist was polite and whether the handover was friendly. Asking satisfied customers at the front desk to leave a quick five-star review on their phone is fast and nearly
costless compared to hiring skilled technicians or purchasing original parts. Prior work links reputation gaming to competitive local markets \cite{luca2016fake,mayzlin2014promotional}. We do not test this mechanism; however, elevated substantive complaint shares appear in every region of the country ($26.0\%$ in the Center, $24.4\%$ in the North, and
$22.2\%$ in the South; Figure~\ref{fig:3d_spatial_map}), indicating a nationwide rather than a local pattern.

Fourth, the Stage~4 star-blind semantic analysis and Goodhart
Distortion Index ($\text{GDI}$;
Figure~\ref{fig:stage4_gdi_failures} and
Tables~\ref{tab:four_stage_network}--\ref{tab:failure_taxonomy})
reveal systematic differences in rating divergence across
network affiliations and degrees of multi-homing. Motivated by
research distinguishing review depth from rating extremity
\cite{mudambi2010helpful}, we apply identical length and concept
criteria to reviews regardless of their star ratings.
Under this classification ($L \ge 2$), overall ratings exceed
substantive-review ratings by $0.67$--$0.83$ stars across the
three insurance networks, compared with $0.57$ stars in the
out-of-network comparison group
(Figure~\ref{fig:stage4_gdi_failures}(a) and
Table~\ref{tab:four_stage_network}, Panel~A). At the network level,
only the Clal difference is statistically distinguishable. Still, the
comparison is confounded by facility type: comparing like with like
(non-bodyshop garages), network
membership is associated with gaps that are $0.41$--$0.59$ stars larger. These differences describe variation in review composition
and reported experiences; they do not, by themselves, identify
a causal effect of network membership. Moreover, some comparison
garages may hold contracts with insurers outside the three
observed networks, limiting the interpretation of this group
as a fully independent baseline.

The multi-homing analysis further qualifies the network-level
pattern (Figure~\ref{fig:stage4_gdi_failures}(a) and
Table~\ref{tab:four_stage_network}, Panel~C).
The gap increases with the number of focal insurers a garage serves
($+0.64\star$, $+0.75\star$, and $+0.77\star$ for $m_i = 1, 2, 3$),
and operational ratings fall accordingly
($3.86\star$, $3.59\star$, and $3.66\star$).
The gradient holds within contracted bodyshops alone, which
requires no external comparison group: multi-insurer bodyshops have
operational ratings $0.43$ stars lower, ten percentage points more
substantive $1\text{--}2\star$ reviews, and gaps $0.24$ stars larger than
single-insurer bodyshops. Thus, the largest divergence is concentrated among providers
with multiple insurer affiliations.
One possible explanation is that serving several insurers
increases coordination demands and capacity pressure.
However, provider size, repair complexity, customer mix,
and review-solicitation practices may also contribute to
these differences.

Complementing the aggregate comparison, our failure-channel
analysis follows the broader principle of examining specific
service dimensions within review text
\cite{pontiki2016semeval}.
Technical workmanship ($\mathcal{V}_1$) is the most frequently
identified complaint channel across all groups. At the same time,
insurer-network samples show higher shares of complaints
concerning timeliness and logistics ($\mathcal{V}_3$),
parts and billing ($\mathcal{V}_2$), and insurer--appraiser
interactions ($\mathcal{V}_4$).
The last category accounts for $4.0\%\text{--}4.9\%$ of
high-specificity reviews in the networks, compared
with $1.3\%$ in the comparison group
(Figure~\ref{fig:stage4_gdi_failures}(b) and
Table~\ref{tab:failure_taxonomy}).
This pattern identifies insurance-related coordination as
a relevant dimension of reported dissatisfaction, although
the difference may also reflect variation in the proportion
of repairs involving an insurer.

Fifth, our metadata-blinded validation benchmark
(Table~\ref{tab:blind_validation}), based on two independent human annotators and one LLM, provides evidence that
the Stage~4 classifier captures a meaningful distinction
between generic commentary and substantive operational
accounts. The validation combines human annotation with
an additional LLM assessment, drawing on research on
LLM-assisted annotation in computational social science
\cite{ziems2024can} and LLM-based sentiment classification
\cite{krugmann2024sentiment}.
Across the stratified sample of $120$ reviews, the automated
classifier achieved $85.0\%$ and $87.5\%$ binary accuracy
($\kappa = 0.700$ and $0.750$) against the two human annotators and
$84.2\%$ ($\kappa = 0.683$) against the LLM annotator,
while the two human annotators agreed with each other on $85.8\%$ of reviews ($\kappa = 0.722$).
The classifier thus agrees with each annotator about as closely as the annotators agree with each other.
For the four-tier classification, agreement within one tier ranged from $95.8\%$ to $98.3\%$, with quadratic-weighted kappa values of $0.820$--$0.847$.
The exact four-tier agreement was lower,
at $66.7\%$ and $71.7\%$ against the two human annotators and $68.3\%$ against the LLM
($60.8\%$ between the two human annotators),
indicating that the broad ordinal alignment coexists
with uncertainty at individual tier boundaries.
These estimates describe the stratified validation sample.
Re-weighted to the corpus tier distribution, the automated
$L \ge 2$ label achieves $74$--$94\%$ precision and a recall of
$37$--$53\%$ against the two human annotators, so the classifier is conservative:
the high-specificity subset is reliable but incomplete.

Examining disagreements also helps assess their potential
effect on the GDI. Among reviews classified as substantive
by the automated pipeline but as generic ($L_1$) by the
two human annotators or the LLM annotator, $12/13$, $3/3$, and $14/15$, respectively,
were five-star reviews. This pattern indicates that the
pipeline retains some positive reviews that the other
annotators consider insufficiently specific. Holding other
classifications fixed, retaining such five-star reviews
can raise substantive-review means and reduce the
corresponding GDI values. The observed disagreements
therefore identify a potential source of attenuation,
but do not establish a lower bound on rating distortion.
Assessing the net effect requires accounting for errors
in both directions and their distribution across providers.

These findings have practical implications for consumers, platforms, and regulators. For consumers, headline star averages and insurer-published $9/10\text{--}10/10$ scores (Table~\ref{tab:harel_internal}) should not be taken at face value; reading longer, detailed reviews that discuss repair work, parts, and turnaround times offers a far more reliable guide to quality \cite{mudambi2010helpful}. For review platforms such as Google Maps, weighting textless five-star clicks identically to detailed operational accounts makes headline scores easy to game \cite{marinescu2021incentives,luca2016reviews}; flagging statistical review bursts and displaying a specificity-weighted rating ($\bar{s}^{(L\ge 2)}_i$) alongside the raw average could reduce the payoff to front-desk review solicitation. For insurers and insurance regulators, network quality audits should disclose how internal scores are computed and should track star-blind substantive complaint rates across workmanship, parts, delays, and appraiser friction (Table~\ref{tab:failure_taxonomy})---particularly among large multi-homing bodyshops.

This study has several limitations that point to avenues for future research. First, while our out-of-network comparison group excludes all garages contracted with the three insurers studied here, some comparison facilities may contract with smaller insurers outside our rosters, and the group consists mostly of non-bodyshop garages; because most bodyshops work with at least one insurer, a fully independent bodyshop comparison group may not exist, which is why we emphasize like-for-like and within-network comparisons. Second, reviewers are self-selected, and our analysis relies on customer review narratives rather than physical post-repair inspections \cite{schneider2012agency,hubbard1998empirical}, so it does not observe hidden technical defects that drivers never detect. Third, Google Maps shows no reviews between November 2023 and June 2024, so 2024 statistics reflect only the second half of the year, and reviews removed by Google before our collection are unobservable. 
Fourth, the validation benchmark does not separately test failure-channel attribution ($\mathcal{V}_1$--$\mathcal{V}_4$), which is defined only for reviews with three stars or fewer; channel shares should be read as lexicon-based indicators. Lastly, the burst test identifies solicitation patterns statistically; it cannot establish the intent behind any individual review, and the higher burst prevalence in contracted networks is not statistically conclusive after adjusting for review volume.

\section{Conclusions and Future Work}
\label{sec:conclusions}
Online star ratings and institutional quality scores are intended to reduce information asymmetry in credence service markets, where consumers cannot easily judge technical quality on their own. Yet when these summary scores become commercial and contractual targets in third-party payer networks, Goodhart's law suggests that providers  may optimize the headline number itself through low-cost reputation management rather than costly improvements in core technical work.

In this study, we introduced a general four-stage auditing framework, combining pooled aggregation, equal provider normalization ($1/N$), campaign anomaly detection corroborated by statistical burst tests, and star-blind process-specificity decomposition ($L_0\text{--}L_3$) validated by two independent metadata-blinded human annotators and an LLM. We applied it to the complete review histories of $731$ automotive repair facilities in Israel ($135{,}372$ reviews of the $688$ facilities with reviews). Our empirical analysis established three main conclusions. First, insurer-published internal quality scores exhibit strong top-end compression ($80.3\%$ of active contracted garages scored $9/10$ or $10/10$) and only a weak positive association with substantive customer repair
evaluations ($\rho = 0.20\text{--}0.28$). In contrast, more than $20\%$ of substantive reviews at top-scored garages carry one or two stars. Second, low-specificity five-star reviews account for $71\%$ of all platform evaluations, producing a Goodhart Distortion Index of $+0.67$ to $+0.83$ stars across the insurance networks (versus $+0.57$ stars
in the out-of-network comparison group); the index rises with the number of insurers a garage serves, and among comparable non-bodyshop garages it is $0.41$--$0.59$ stars larger inside the networks. Third, statistical burst detection reveals patterns consistent with widespread five-star solicitation campaigns: burst-week reviews are $95\%$ five-star and disproportionately written by reviewers with few Google reviews in total and posted during business hours, campaigns occurred at $42$--$46\%$ of contracted garages, and their share of five-star reviews rose from about $4\%$ in 2017--2018 to $15$--$17\%$ in 2025--2026. As headline network ratings recovered to $4.59\star$ in 2026, $21.8\%$ of substantive repair accounts still carried one or two stars, most often describing workmanship defects and turnaround delays.

Several promising directions for future work emerge from this study. First, because our four-stage methodology and the Goodhart Distortion Index ($\text{GDI}_i$) are domain-agnostic, future research can apply this auditing pipeline to other credence and third-party payer markets where providers answer simultaneously to institutional payers and individual consumers, such as managed-care healthcare clinics, dental networks, legal panels, and home-warranty contractors. Second, future studies can link star-blind review metrics ($\bar{s}^{(L\ge 2)}_i$ and channel indicators $\mathcal{V}_1\text{--}\mathcal{V}_4$) with administrative insurance records---such as repeat-repair claims, post-repair mechanical inspections, and contract termination data, to measure how closely linguistic failure channels predict physical repair defects and insurer network re-contracting. Third, from a platform-design perspective, controlled user experiments can test how displaying specificity-weighted ratings ($\bar{s}^{(L\ge 2)}_i$) or review-specificity badges alongside raw star averages alters consumer provider selection and reduces providers' incentives to engage in front-desk review solicitation.

\section*{Data and Code Availability}

Upon acceptance, we will publicly release the analysis code, lexicons, and a pseudonymized dataset containing review-level ratings, dates, and derived labels, provider--insurer affiliations, and the validation benchmark annotations. Review text and platform identifiers are not redistributed; the mapping to Google review and place identifiers is available to researchers on request under a data use agreement.
\phantomsection
\section*{Acknowledgments} 
We gratefully acknowledge the support provided through the
Gemini Academic Program Award. Large language models,
primarily Gemini and Claude, alongside other LLMs and AI tools, assisted with the
research process and manuscript preparation. The author
takes full responsibility for the methodology, analyses,
interpretation of results, and final content of the paper.

\phantomsection
\bibliographystyle{unsrt}
\bibliography{sample}

\appendix
\setcounter{table}{0}
\renewcommand{\thetable}{S\arabic{table}}

\begin{table*}[htbp]
  \centering
  \caption{Framework parameters: final values, meaning, and how each value was chosen.}
  \label{tab:parameter_settings}
  \small
  \setlength{\tabcolsep}{6pt}
  \renewcommand{\arraystretch}{1.25}
  \begin{tabularx}{\textwidth}{@{}
      >{\raggedright\arraybackslash}p{1.2cm}
      >{\raggedright\arraybackslash}p{1.9cm}
      >{\raggedright\arraybackslash}X
      >{\raggedright\arraybackslash}X
  @{}}
  \toprule
  \textbf{Parameter} & \textbf{Value} & \textbf{Meaning} & \textbf{How the value was chosen} \\
  \midrule
  \multicolumn{4}{@{}l}{\textit{Stage 3: superficial filter and campaign flag ($f_{i,j}$, $C_i$)}} \\
  \addlinespace[2pt]
  $\theta_w$ & $15$ words &
  Minimum length for a $5\star$ review to count as substantive rather than superficial ($f_{i,j}$). &
  Midpoint of $Q_3(w \mid M=0)=14$ and $Q_1(w \mid M\ge 1)=16$. \\
  $t^*$ & $2026$ &
  Audit window in which campaigns are detected. &
  Most recent observation year ($19{,}923$ reviews). \\
  $n_{\min}$ & $10$ reviews &
  Minimum number of reviews in $t^*$ for a provider to be evaluated for a campaign. &
  Median 2026 review volume of active providers. \\
  $\gamma$ & $0.75$ ($75\%$) &
  Minimum share of superficial $5\star$ reviews in $t^*$ to flag a campaign ($C_i=1$). &
  75th percentile of provider-year superficial shares in 2018--2023; flags $63$ of $313$ eligible providers ($20\%$). Robustness: $\gamma = 0.55, 0.65$ and the burst test. \\
  \midrule
  \multicolumn{4}{@{}l}{\textit{Stage 4: specificity tiers and GDI ($L_0$--$L_3$, $\mathrm{GDI}_i$)}} \\
  \addlinespace[2pt]
  $\theta_0$ & $5$ words &
  Below this length a review is empty or minimal ($L_0$). &
  $52.5\%$ of reviews have fewer than $5$ words; $Q_1(w \mid M=0)=4$. \\
  $\theta_1$ & $15$ words &
  Minimum length, with $M\ge 1$ concept, for a specific operational review ($L_2$). &
  Midpoint of $Q_3(w \mid M=0)=14$ and $Q_1(w \mid M\ge 1)=16$. \\
  $\theta_2$ & $30$ words &
  Minimum length, with $M\ge 2$ concepts, for a detailed multi-concept review ($L_3$). &
  Median length of operational reviews, $Q_2(w \mid M\ge 1)=29$. \\
  $n_{\text{spec}}$ & $3$ reviews &
  Minimum number of specific reviews ($L\ge 2$) to compute $\bar{s}^{(L\ge 2)}_i$ and $\mathrm{GDI}_i$. &
  Prevents a single detailed review from determining the provider mean. \\
  \bottomrule
  \end{tabularx}
  \end{table*}

\begin{table*}[htbp]
\centering
\caption{Operational Channel Vocabulary ($\mathcal{V}_1\text{--}\mathcal{V}_4$) and Non-Operational Courtesy/Superlative Lexicon Used in the Automotive Repair Audit.}
\label{tab:appendix_vocabulary}
\small
\begin{tabular}{p{3.2cm}p{3.3cm}p{8.6cm}}
\toprule
\textbf{Channel} & \textbf{Sub-Category} & \textbf{Matched Concepts (English Terms \& Hebrew Transliterations)} \\
\midrule
\textbf{Technical execution ($\mathcal{V}_1$)} & Bodywork \& Paint Execution &
bodywork (\emph{pachachut}), paint / painting (\emph{tzeva}, \emph{tzvi'a}), color / shade matching (\emph{gavan}, \emph{hat'amat tzeva}), paint peeling (\emph{kiluf}, \emph{mitkalef}), scratch / scratches (\emph{srita}, \emph{sritot}), panel gaps (\emph{revachim}), unaligned / crooked (\emph{lo yashar}, \emph{akum}), straightening (\emph{yishur}),
polish / buffing (\emph{polish}, \emph{litush}), bad paint. \\[4pt]
& Structural \& Exterior Components &
collision / accident (\emph{te'una}), repair (\emph{tikun}), bumper (\emph{pagosh}, \emph{tambon}), door (\emph{delet}), fender (\emph{kanaf}), hood (\emph{michseh mano'a}), trunk (\emph{ta mit'an}), chassis / frame (\emph{shilda}, \emph{shasi}), assembly / disassembly (\emph{harkava}, \emph{piruk}). \\[4pt]
& Mechanical \& Electrical Systems &
engine (\emph{mano'a}), transmission / gearbox (\emph{gir}), brakes (\emph{blamim}, \emph{breksim}), air conditioning (\emph{mazgan}, \emph{mazgan lo}), electrical system (\emph{chashmal}), warning light (\emph{nura}). \\[4pt]
& Workmanship Defects \& Recurrence &
leak (\emph{nezila}), noise / rattle / vibration (\emph{ra'ash}, \emph{re'ashim}, \emph{re'idot}), fault / malfunction / not working (\emph{takala}, \emph{lo oved}, \emph{hitkalkel}), poor / amateurish work (\emph{chovavani}, \emph{avoda gru'a}, \emph{tikun garu'a}, \emph{pachachut gru'a}), negligence (\emph{rashlanut}), caused damage / broke
(\emph{nezek}, \emph{shavru}, \emph{harsu}, \emph{drika}), not fixed (\emph{lo tiknu}), repeat return visits (\emph{chazarti}, \emph{pa'amayim}, \emph{shalosh pe'amim}, came back). \\
\midrule
\textbf{Parts and billing integrity ($\mathcal{V}_2$)} & Replacement Parts Authenticity &
spare parts (\emph{chalafim}, \emph{chalakim}), original / OEM part (\emph{mekori}), aftermarket / non-original (\emph{tachlifi}, \emph{tachlifiyim}, \emph{lo mekori}), cheap / low-grade part (\emph{zol}, \emph{chalakim sug}), used / salvaged part (\emph{meshumash}, \emph{mipiruk}), mismatched part (\emph{chelek lo mat'im}), did not replace (\emph{lo
hechlifu}). \\[4pt]
& Billing \& Commercial Honesty &
overcharged / billed (\emph{chiyvu}, \emph{gavu kesef}), inflated invoice (\emph{nipchu}), lie / liars (\emph{sheker}, \emph{shakranim}, lied), fraud / cheaters / scam (\emph{rama'im}, \emph{rama'ut}, \emph{ganavim}, \emph{nochlim}, \emph{oketz}, cheated, fake). \\
\midrule
\textbf{Timeliness and logistics ($\mathcal{V}_3$)} & Turnaround Duration \& Delays &
delay / lateness (\emph{ikuv}, \emph{ichur}, delay), two weeks / three weeks / a month (\emph{shvu'ayim}, \emph{shlosha shvu'ot}, \emph{chodesh}, weeks), days in the garage (\emph{yamim bamusach}), long time / slow (\emph{zman rav}, \emph{iti}, slow), dragging out / red tape (\emph{mericha}, \emph{morchim}, \emph{schavat}), waiting (\emph{hamtana},
\emph{chikiti}). \\[4pt]
& Communication \& Handover Logistics &
no answer / did not return calls (\emph{lo onim}, \emph{lo chozrim}, no answer, ignored), back-and-forth runaround (\emph{lech vashov}, \emph{tirtur}, \emph{tirteru}), tow truck (\emph{grar}), left without a car / inadequate replacement car (\emph{bli rechev}, \emph{rechev chalufi katan}). \\
\midrule
\textbf{Insurer and appraiser interactions ($\mathcal{V}_4$)} & Contracting Insurer \& Network Status &
insurance / insurance company (\emph{bituach}, \emph{chevrat habituach}), contracted network garage (\emph{musach hesder}, \emph{behesder}), insurance agent (\emph{sochen bituach}), policy (\emph{polisa}), Harel (\emph{Harel}), The Phoenix (\emph{HaPhoenix}, \emph{Phoenix}), Clal Insurance (\emph{Clal Bituach}). \\[4pt]
& Appraiser \& Claim Authorization &
appraiser (\emph{shamai}, appraiser), insurance claim (\emph{tvi'a}, claim), deductible / co-payment (\emph{hashtatfut atzmit}, deductible), replacement-vehicle entitlement (\emph{rechev chalufi}). \\
\midrule
\textbf{Non-operational courtesy \& superlatives ($\mathcal{V}_0$)} & Front-Desk Courtesy \& Generic Praise &
receptionist / secretary / office (\emph{pkida}, \emph{mazkira}, \emph{kabala}, \emph{misrad}), polite / kind / nice (\emph{adiv}, \emph{nechmad}, \emph{na'im}), smile (\emph{chiyuch}), coffee (\emph{kafe}), personal/warm attitude (\emph{yachas ishi}, \emph{yachas cham}), champions / number~1 / cannon / 10 out of 10 / highly recommend (\emph{alufim},
\emph{mispar 1}, \emph{totachim}, \emph{tziyun 10}, \emph{mumlatz bechom}, \emph{mushlam}). \\
\bottomrule
\end{tabular}
\end{table*}

\begin{table*}[!htbp]
\centering
\caption{Metadata-Blinded Validation Benchmark
($N = 120$ Stratified Metadata-Stripped Reviews):
Confusion Matrices and Pairwise Inter-Annotator Concordance. Fleiss' $\kappa$ across the three independent annotators (binary task) is $0.721$.}
\label{tab:blind_validation}
\small
\setlength{\tabcolsep}{4pt}
\renewcommand{\arraystretch}{1.2}

\begin{adjustbox}{max width=\textwidth}
\begin{tabular}{@{}lcccc@{\hspace{1em}}cccc@{\hspace{1em}}ccccc@{}}
\toprule
& \multicolumn{4}{c}{\textbf{Blind Human Annotator 1}}
& \multicolumn{4}{c}{\textbf{Blind Human Annotator 2}}
& \multicolumn{4}{c}{\textbf{Blind Gemini 4 Hydrogen}}
& \\
\cmidrule(lr){2-5}
\cmidrule(lr){6-9}
\cmidrule(lr){10-13}
\makecell[l]{\textbf{Automated}\\\textbf{Stage-4 Tier}}
& $L_0$ & $L_1$ & $L_2$ & $L_3$
& $L_0$ & $L_1$ & $L_2$ & $L_3$
& $L_0$ & $L_1$ & $L_2$ & $L_3$
& \makecell{\textbf{Row}\\\textbf{Total}} \\
\midrule
Automated $L_0$ ($w<5$)
& \textbf{27} & 3 & 0 & 0
& \textbf{28} & 2 & 0 & 0
& \textbf{30} & 0 & 0 & 0
& 30 \\
\makecell[l]{Automated $L_1$\\(Generic / Courtesy)}
& 1 & \textbf{24} & 5 & 0
& 4 & \textbf{14} & 7 & 5
& 1 & \textbf{25} & 4 & 0
& 30 \\
\makecell[l]{Automated $L_2$\\(Specific Operational)}
& 0 & 11 & \textbf{19} & 0
& 0 & 3 & \textbf{19} & 8
& 0 & 13 & \textbf{12} & 5
& 30 \\
\makecell[l]{Automated $L_3$\\(Multi-Concept Detailed)}
& 0 & 2 & 18 & \textbf{10}
& 0 & 0 & 5 & \textbf{25}
& 0 & 2 & 13 & \textbf{15}
& 30 \\
\midrule
\textbf{Column Total}
& 28 & 40 & 42 & 10
& 32 & 19 & 31 & 38
& 31 & 40 & 29 & 20
& \textbf{120} \\
\bottomrule
\end{tabular}
\end{adjustbox}

\par\vspace{0.8em}

\begin{adjustbox}{max width=\textwidth}
\begin{tabular}{@{}lccccc@{}}
\toprule
\multicolumn{6}{@{}l@{}}{\textbf{Pairwise Concordance Metrics ($N=120$)}} \\
\midrule
\makecell[l]{\textbf{Pairwise}\\\textbf{Comparison}}
& \makecell{\textbf{Binary}\\\textbf{Accuracy}}
& \makecell{\textbf{Cohen's}\\$\boldsymbol{\kappa}$}
& \makecell{\textbf{Binary}\\$\boldsymbol{F_1}$}
& \makecell{\textbf{Within}\\$\boldsymbol{\pm 1}$ \textbf{Tier}}
& \makecell{\textbf{Weighted}\\$\boldsymbol{\kappa_w}$} \\
\midrule
Automated Stage-4 vs.\ Annotator 1 & 85.0\% ($102/120$) & 0.700 & 83.9\% & 98.3\% ($118/120$) & 0.820 \\
Automated Stage-4 vs.\ Annotator 2 & 87.5\% ($105/120$) & 0.750 & 88.4\% & 95.8\% ($115/120$) & 0.847 \\
Automated Stage-4 vs.\ Gemini 4 Hydrogen & 84.2\% ($101/120$) & 0.683 & 82.6\% & 98.3\% ($118/120$) & 0.844 \\
\addlinespace
Annotator 1 vs.\ Annotator 2 & 85.8\% ($103/120$) & 0.722 & 86.0\% & 96.7\% ($116/120$) & 0.791 \\
Annotator 1 vs.\ Gemini 4 Hydrogen & 89.2\% ($107/120$) & 0.778 & 87.1\% & 97.5\% ($117/120$) & 0.807 \\
Annotator 2 vs.\ Gemini 4 Hydrogen & 83.3\% ($100/120$) & 0.676 & 83.1\% & 93.3\% ($112/120$) & 0.769 \\
\bottomrule
\end{tabular}
\end{adjustbox}
\end{table*}


\end{document}